\documentclass[fleqn,10pt]{wlscirep}
\usepackage[utf8]{inputenc}
\usepackage[T1]{fontenc}
\usepackage{algpseudocode}
\usepackage{algorithm}
\usepackage{subcaption}
\usepackage{amsmath}
\usepackage{amssymb}
\usepackage{graphicx}
\usepackage{amsthm} 

\theoremstyle{definition}
\newtheorem{definition}{Definition}
\newtheorem{assumption}{Assumption} 

\theoremstyle{plain}

\theoremstyle{remark}

\title{The Predicate-Based Formulation for Large-Scale Discrete Quadratic Optimization}

\author[1,*]{Hirotaka Irie}
\author[1]{Satoshi Suzuki}
\author[2]{Tetsuro Sakamoto}
\author[1]{Yasutaka Kuriya}
\author[2]{Takuma Usui}
\author[2]{Takeshi Shimada}
\author[1]{Takuto Kawai}
\author[1]{Ananthajit Ajaya Kumar}
\author[1]{Ryunosuke Hamada}
\author[1]{Akira Miki}
\author[1]{Daisuke Hatano}
\author[2]{Kosuke Suzuki}
\affil[1]{DENSO CORPORATION, 1-1, Showa-cho, Kariya, Aichi 448-8661, Japan}
\affil[2]{Fixstars Corporation, 31F BLUE FRONT SHIBAURA TOWER S 1-1-1 Shibaura, Minato-ku. Tokyo 105-0023, Japan}
\affil[*]{corresponding author, hirotaka.irie.j3a@jp.denso.com}

\begin{abstract}
Scaling quantum-inspired and classical quadratic optimization to large problems is severely hindered by memory constraints. 
Explicitly storing interaction tables for Quadratic Unconstrained Binary Optimization (QUBO) or Discrete Quadratic Models (DQM) requires $O(N^2)$ storage. 
We propose the Predicate-Based Formulation, which represents structured pairwise interactions exactly through rule-based predicates and associated coefficients. 
By evaluating these predicates on the fly, the formulation computes exact local objective differences without materializing expanded interaction tables. 
For sequencing and assignment problems common in logistics and manufacturing, this reduces the model footprint from $O(N^2)$ to $O(N)$, where $N$ is the total number of variable states. 
Although the framework applies broadly to classes such as scheduling and vehicle routing, we evaluate its scaling limits on the Traveling Salesperson Problem (TSP) as a stringent benchmark of state-space growth. 
For the TSP, a model with $N \approx 3.22 \times 10^9$ states fits entirely within the 80 GB memory of a single NVIDIA H100 GPU. 
By eliminating dense matrix-vector operations, this predicate-gated evaluation achieves highly favorable runtime scaling compared to general-purpose MIP and CP solvers. 
Furthermore, because each GPU retains a fully replicated compact model, distributed execution across up to 1,024 GPUs on the ABCI-Q supercomputer efficiently coordinates solution exchanges, significantly enhancing solution quality under fixed iteration budgets.  
\end{abstract}

\begin{document}

\raggedbottom
\setlength{\parskip}{0pt}
\setlength{\parsep}{0pt}
\maketitle
\thispagestyle{empty}

\section{Introduction}
Quantum-inspired optimization uses classical computation to solve combinatorial optimization problems, drawing on ideas from quantum optimization, including quantum annealing \cite{Kadowaki-Nishimori}. 
Many such methods represent an optimization problem as an Ising model \cite{lucas2014ising} or an equivalent quadratic unconstrained binary optimization (QUBO) model \cite{glover2019qubo}.
Methods such as Simulated Bifurcation \cite{goto2019simulatedbifurcation} and Momentum Annealing \cite{okuyama2019binary} allow many variables to be updated simultaneously, making them suitable for parallel execution on GPUs and other computing hardware.
Following this breakthrough in massive-parallel hardware execution, high-throughput annealing solvers based on massively parallel simulated annealing and heuristic sampling were also developed, including the Fixstars Amplify Annealing Engine \cite{fixstars_amplify_ae} and Vector Annealer \cite{nec_vector_annealer}.
These methods accelerate the search for solutions, but they still require the quadratic model to be stored in memory. For a dense model, the number of pairwise coefficients grows quadratically with the number of variables. Parallelizing the search does not reduce this storage requirement.
For industrial optimization, mixed-integer programming \cite{gurobi} and constraint-programming or satisfiability-based solvers \cite{perron2023cpsatlp} provide reference methods for evaluating solution quality and runtime. When structured industrial problems are instead represented by explicit QUBO or DQM coefficient tables, two representation-level limitations arise.

Explicitly storing a dense quadratic model creates two problems for large structured optimization tasks. First, the pairwise coefficient table requires $O(N^2)$ storage, where $N=\sum_{i=1}^{n} k_i$ is the total number of possible values across all variables, and $k_i$ is the number of values in the domain of variable $x_i$. For example, combining 100 vehicles, 100 jobs, and 200 time slots yields two million possible vehicle-job-time assignments. A dense pairwise table at this scale is infeasible. Second, \textbf{Loss of structural meaning:} Logical constraints---such as sequence precedence, cyclic adjacency, and resource conflicts---are irreversibly flattened into homogeneous quadratic coefficients. Once compiled into a dense matrix, the underlying semantic geometry of the problem is lost. This amnesia prevents solvers from exploiting the known topology for intelligent candidate generation and fast local evaluation. DQM provides a more direct representation of multi-valued decisions \cite{zaborniak2023discrete}, but it does not remove these two problems. Explicitly storing pairwise interactions between all possible values can still require a large coefficient table, and the structural meaning of its entries remains implicit.

Existing approaches address different parts of these limitations. Factor graphs represent a global objective as a collection of local factors, making the dependencies among variables explicit \cite{kschischang2001factor}. They provide a general framework for graphical inference and message passing. However, a factor-graph representation does not by itself determine how pairwise interactions between values of different variables can be represented exactly using a compact set of reusable predicates and coefficients. Another line of research develops compact QUBO formulations by reducing the number of auxiliary binary variables and penalty terms through improved encodings and constraint transformations \cite{pichugina2024compact}. These methods reduce the size of the binary QUBO model. In contrast, the problem considered here is how to avoid explicitly storing pairwise interactions between the possible values of multi-valued variables while preserving the structural rules that define those interactions.

Together, these studies address either the explicit representation of problem structure or the reduction of binary QUBO encodings. The present work considers a different setting: structured discrete quadratic problems in which many pairwise interactions between variable values can be defined exactly using a compact set of reusable rules and coefficients. Explicitly expanding these interactions into a QUBO or DQM can still produce a large or dense coefficient table, even when the underlying rules are compact. 
To avoid this expansion, we propose the \textbf{Predicate-Based Formulation}. 
The formulation represents pairwise interactions exactly using predicates and associated coefficients, without storing a coefficient for every pairwise interaction. Each predicate specifies when a structural relation holds, and its associated coefficient specifies the resulting contribution to the objective. 
To optimize the objective directly from this representation, we develop an exact local-evaluation procedure, which we call \textbf{predicate-gated local evaluation}. 
For each candidate move, the procedure computes the exact change in the objective value using only the terms whose values may change.
It therefore computes the exact objective difference without constructing the expanded pairwise interaction coefficient table.

The proposed formulation makes two principal contributions. 
First, it represents structured pairwise interactions exactly without storing a coefficient for every pairwise interaction. Under the conditions specified in the Methods, the required storage grows as $O(N)$ rather than $O(N^2)$. This reduction is obtained only when the predicates, coefficients, and their support information can be stored compactly. 
Second, the formulation retains the structural relations used to define the objective. These relations are used by predicate-gated local evaluation to compute exact objective differences and can also be used when defining problem-specific search moves. The formulation provides the representation and evaluation mechanism, but the search moves must be selected separately for each problem.

To establish general applicability, we provide exact predicate formulations across diverse combinatorial classes in the Supplementary Material. For empirical validation, we use the TSP as an extreme scaling test case to examine four aspects: (i) model memory, to verify that the compact formulation overcomes the QUBO storage bottleneck; (ii) local-evaluation time, to confirm that evaluating predicates does not introduce prohibitive computational overhead compared to matrix operations; (iii) solution quality, to assess whether the compressed representation preserves effective local search; and (iv) distributed search, to evaluate multi-GPU scaling under complete local model replication.

The following sections present the experimental results, discuss their implications and limitations, and provide the mathematical definitions, optimization algorithms, and implementation details in the Methods.

\begin{figure}[!t]
\centering
\includegraphics[width=0.88\linewidth]{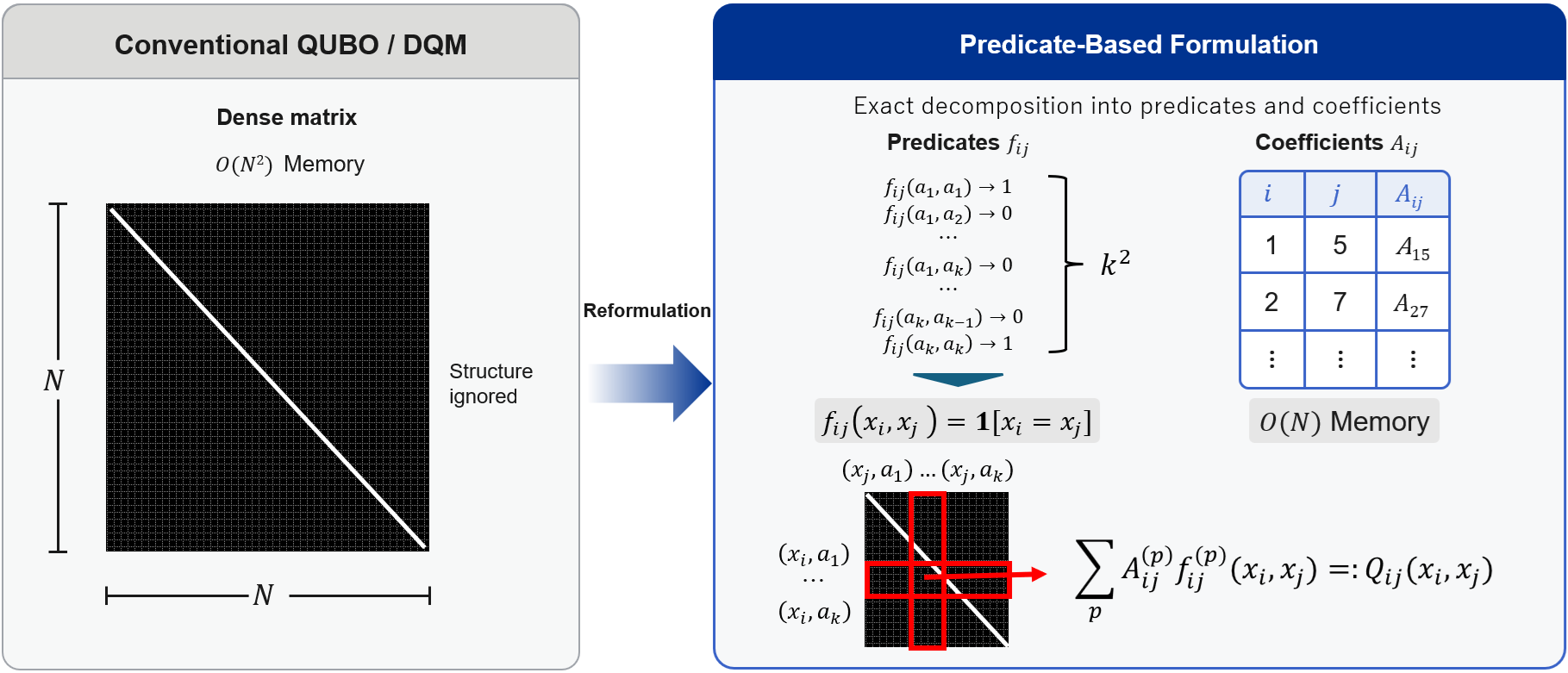}
\caption{\textbf{Overview of the Predicate-Based Formulation.} A conventional QUBO or DQM explicitly stores pairwise interaction coefficients between possible values of variables in an $N\times N$ coefficient matrix. The proposed formulation exactly represents the supported pairwise interactions using predicate types $p\in\mathcal{P}$, their ordered-pair supports $E^{(p)}$, and the associated predicates and coefficients, without explicitly storing every pairwise interaction coefficient.}
\label{fig:predicate_overview}
\end{figure}
\section{Results}
\label{sec:results}

\textbf{Experimental scope.} 

The random-instance generation procedure and the instance selection and experimental settings are described in Section~\ref{sec:supp_instance_generation} and Section~\ref{sec:supp_instances} of the Supplementary Material, respectively.
While the proposed formulation applies broadly across combinatorial problems (summarized in Table 4), we focus the performance evaluation on the TSP as a rigorous scaling stress test. Because pairwise interactions and domain sizes expand systematically with problem size, the TSP exhibits the $O(N^2)$ memory bottleneck of conventional QUBO most severely. This setting allows us to directly test the core premises of our proposal: (i) that the formulation achieves exact $O(N)$ storage compression in practice, and (ii) that predicate-gated local evaluation remains computationally efficient without the severe runtime penalties that logical conditions might otherwise introduce. The experiments include benchmark instances from TSPLIB and synthetically generated random TSP instances.
\subsection{Memory scaling of the TSP representation}
\begin{figure}[!t]
\centering
\begin{subfigure}[t]{0.48\linewidth}
\centering
\includegraphics[width=\linewidth]{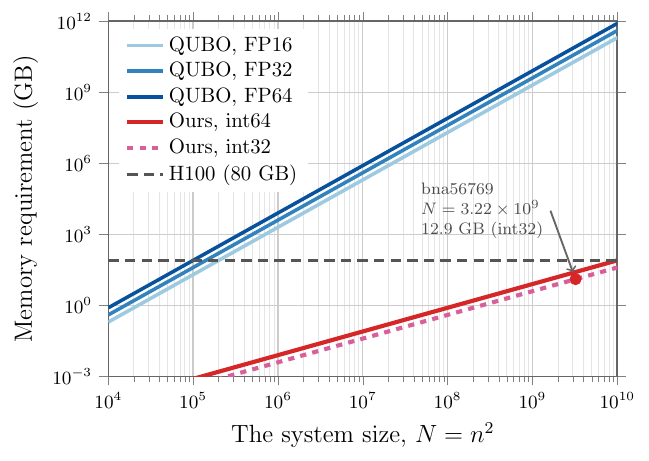}
\caption{Memory footprint scaling.}
\end{subfigure}\hfill
\begin{subfigure}[t]{0.48\linewidth}
\centering
\includegraphics[width=\linewidth]{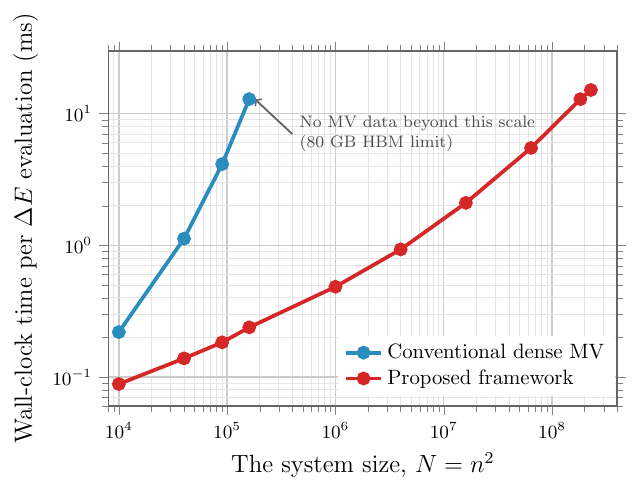}
\caption{Local-update time scaling.}
\end{subfigure}
\caption{\textbf{Memory and local-evaluation scaling for TSP.} (a) Estimated memory requirements as a function of the total number of possible values across all variables $N$ for dense representations using FP16, FP32, and FP64 coefficients, a fixed-density sparse representation with $0.1\%$ nonzero coefficients, and the predicate-based representation. The horizontal line indicates the 80~GB HBM capacity of a single NVIDIA H100 GPU. (b) Wall-clock time per objective-difference evaluation as a function of $N=n^2$ for predicate-gated local evaluation and the dense matrix-vector baseline.}
\label{fig:runtime_profile}
\end{figure}

We first measured how the memory required by the TSP representation changes with $N$. For an $n$-city TSP, each of the $n$ city variables $x_i$ has domain $\mathbb{Z}_n$ and therefore $k_i=n$ possible values. Thus, $N=\sum_{i=1}^{n} k_i=n^2$ is the total number of possible values across all variables.
As shown in Figure~\ref{fig:runtime_profile}(a), a dense representation with 32-bit coefficients requires $4N^2$ bytes. It therefore exceeds the 80~GB High Bandwidth Memory (HBM) of a single NVIDIA H100 GPU at approximately $N=1.4\times10^5$. The fixed-density sparse representation evaluated here stores only $0.1\%$ of the coefficients, but its memory requirement still grows quadratically with $N$.

For the TSP formulation, the predicate-based representation stores the $n^2=N$ entries of the distance matrix instead of storing a pairwise interaction coefficient for every pair of possible values of different variables. Its memory requirement therefore grows linearly with $N$. The general conditions for obtaining this scaling are given in the Methods.

For example, the 56,769-city instance bna56769 has approximately $N \approx 3.22\times10^9$. A dense representation with 32-bit coefficients would require approximately 41.5~EB, whereas the evaluated predicate-based representation requires 12.9~GB and fits on a single H100 GPU. Thus, for this TSP formulation, the predicate-based representation allows a model that cannot be stored as a dense coefficient table to be stored and evaluated on a single GPU while preserving the objective exactly.

\subsection{Local-evaluation runtime}
We next measured the time required to evaluate the objective-value change for a candidate move. We refer to this quantity as the \emph{local-evaluation time}. Predicate-gated local evaluation computes this change exactly using only the terms whose values may change, without constructing the full pairwise interaction coefficient table. We compared its local-evaluation time with the time required by a dense matrix-vector baseline.

The dense baseline uses optimized symmetric matrix-vector multiplication (SYMV) with 32-bit coefficients. It explicitly processes the dense coefficient matrix to evaluate candidate changes. In contrast, the predicate-based implementation evaluates candidate moves directly from the predicates and their associated coefficients. Multiple candidate moves from different search states are evaluated concurrently on the GPU. Because this evaluation is performed repeatedly during the search, its execution time directly affects the number of candidate moves that the solver can process. 

Evaluating predicates when they are needed avoids reading the full dense coefficient matrix, but introduces logical operations that are not required by the matrix-vector baseline. It may also reduce GPU efficiency when different threads evaluate different conditions. In the present TSP implementation, the predicates consist of simple logical conditions, and only the terms whose values may change are evaluated. 

Figure~\ref{fig:runtime_profile}(b) shows the local-evaluation time for the two implementations. The time required by the dense baseline increases more rapidly with $N$. Predicate-gated local evaluation remains executable over the full evaluated range and shows a slower increase in execution time. For the TSP predicates and GPU implementation evaluated here, the cost of evaluating the predicates is smaller than the cost avoided by not processing the dense coefficient matrix. This result is specific to the evaluated predicates and implementation; more complex predicates may require additional evaluation time.

\begin{figure}[!t]
\centering
\begin{subfigure}[t]{0.48\linewidth}
\centering
\includegraphics[width=\linewidth]{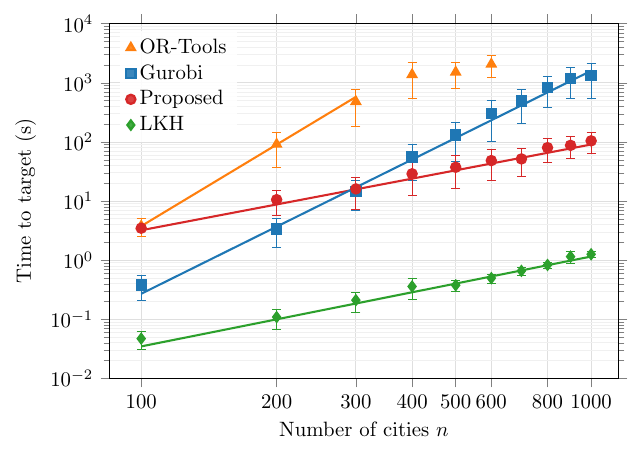}
\caption{Measured time-to-target.}
\end{subfigure}\hfill
\begin{subfigure}[t]{0.48\linewidth}
\centering
\includegraphics[width=\linewidth]{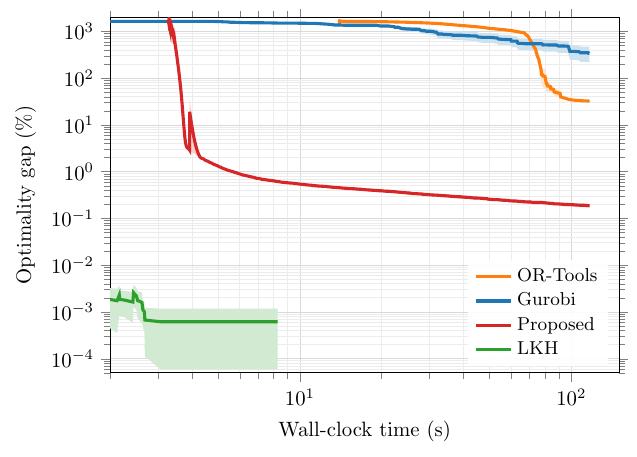}
\caption{Optimality-gap trajectories.}
\end{subfigure}
\caption{\textbf{Time-to-target and convergence comparison on random TSP instances.}(a) The mean and standard error were calculated in log-space and then transformed back to the original scale for plotting. (b) Mean optimality gap as a function of wall-clock time for the 600-variable problems. Shaded regions show the standard deviation.}
\label{fig:solver_comparison}
\end{figure}

\subsection{Time-to-target comparison} \label{sec:time_to_target}
We compare the proposed solver with Gurobi, OR-Tools CP-SAT, and LKH.
The proposed solver was evaluated on one ABCI-Q compute node using four NVIDIA H100 GPUs. 
Gurobi and OR-Tools CP-SAT are included as general-purpose optimization baselines to examine representation scaling, whereas LKH is reported separately as a specialized TSP reference. 
The primary objective of this comparison is not to rival highly optimized, domain-specific TSP heuristics in absolute runtime, but to confirm that the predicate-based formulation scales favorably compared to general-purpose baselines as problem size increases. 
Because the solvers were executed on different hardware platforms, the reported wall-clock times compare the evaluated solver-hardware configurations and are not normalized for hardware equivalence.
Detailed solver versions, parameter settings, hardware environments, and timing boundaries are provided in Section~\ref{sec:supp_instances} of the Supplementary Material.

For each instance, the target was defined using the solution quality reached by the proposed solver after 60,000 search iterations. 
A common runtime limit of 3,600 seconds was applied to all solvers and problem sizes. 
Runs that did not reach the target within this limit were recorded as not reached. 
For each solver seed, the target-reaching time was defined as the first wall-clock time at which the solver reached the instance-specific target. 
For each instance, target-reaching times were averaged only over the seeds that reached the target among the 10 evaluated seeds. 
Unreached runs were excluded rather than assigned 3,600 seconds. 
Instances for which all 10 seeds failed to reach the target were also excluded. 
The time-to-target reported at each problem size is the mean of these instance-level averages over the remaining instances among the 10 independently generated instances, with error bars showing their across-instance standard deviation. 
These statistics are conditional on target attainment and do not estimate the mean time required for an arbitrary run to reach the target.

Figure~\ref{fig:solver_comparison}(a) shows the time-to-target as a function of problem size. Each marker and error bar show the mean and standard deviation of the instance-level averages defined above. The numbers of contributing seeds and instances can be smaller than 10 when some runs do not reach the target. The lines show linear regressions fitted to the plotted mean values in log-log space.
For OR-Tools CP-SAT, the regression includes only the problem sizes from 100 to 300 variables, for which all evaluated runs reached the target. The partially reached results from 400 to 600 variables are shown but excluded from the regression. Their means describe only successful runs and omit unsuccessful attempts, so they should not be interpreted as unconditional time-to-target estimates. For the other solvers, the regressions use the mean values from 100 to 1,000 variables. The fitted slopes indicate that the time-to-target of Gurobi and OR-Tools CP-SAT increases more rapidly with problem size than that of the proposed solver over the evaluated range. The principal observation is therefore the difference in the fitted growth rates, rather than the runtime at a single problem size. The regressions describe only the evaluated ranges and do not establish the behavior of Gurobi or OR-Tools CP-SAT on the larger TSP instances considered elsewhere in this study.

Figure~\ref{fig:solver_comparison}(b) shows the optimality-gap trajectories for the 600-variable problems. At each wall-clock time, the lines and shaded regions show the mean and standard deviation, respectively, over 10 independently generated instances and 10 solver seeds per instance. 
The proposed solver reduces the optimality gap more rapidly than Gurobi and OR-Tools CP-SAT over the evaluated time range and reaches the instance-specific target earlier. 
These trajectories show the time-dependent search behavior underlying the time-to-target differences summarized in Figure~\ref{fig:solver_comparison}(a).

\subsection{Solution quality with additional computing resources}
\label{sec:distributed_experiments}
We evaluated how the solution quality changes when additional computing resources are used for distributed search on ABCI-Q \cite{Takano2025ABCIQ}. The experiments use randomly generated TSP4000 and TSP8000 instances, with 4000 and 8000 variables, respectively, as well as the TSPLIB benchmark instances \emph{d15112} and \emph{bna56769}. The random-instance generation procedure is described in Section~\ref{sec:supp_instance_generation} of the Supplementary Material. The problem settings and search budgets are described in Section~\ref{sec:supp_instances} of the Supplementary Material.
The experiments use 1 to 256 compute nodes, with four NVIDIA H100 GPUs per node. Each GPU stores the entire compact model and runs its own search. Selected candidate solutions are shared among the GPUs, while the compact model remains stored locally on each GPU. 
Each GPU performs 60,000 search iterations. Increasing the number of compute nodes therefore increases both the number of parallel searches and the total amount of computation. This experiment evaluates how the solution quality changes when additional computing resources are used; it does not measure whether additional nodes reduce the wall-clock time required to reach the same solution quality.

\begin{figure}[!t]
\centering
\begin{subfigure}[t]{0.48\linewidth}
\centering
\includegraphics[width=\linewidth]{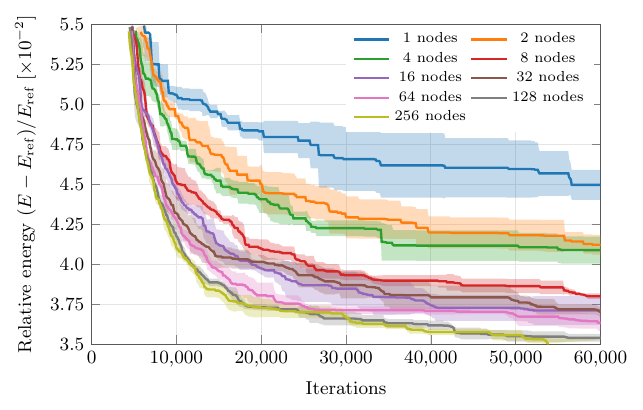}
\caption{Relative-energy trajectories for TSP8000 across compute-node counts.}
\end{subfigure}\hfill
\begin{subfigure}[t]{0.48\linewidth}
\centering
\includegraphics[width=\linewidth]{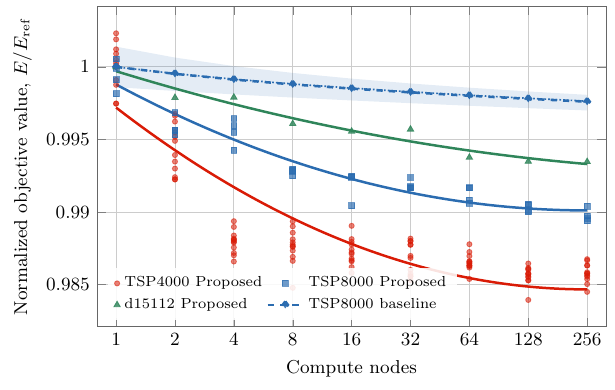}
\caption{Normalized objective value versus compute-node count for TSP4000, TSP8000, and d15112, together with the TSP8000 multi-start baseline.}
\end{subfigure}

\vspace{0.6em}
\begin{subfigure}[t]{0.48\linewidth}
\centering
\includegraphics[width=\linewidth]{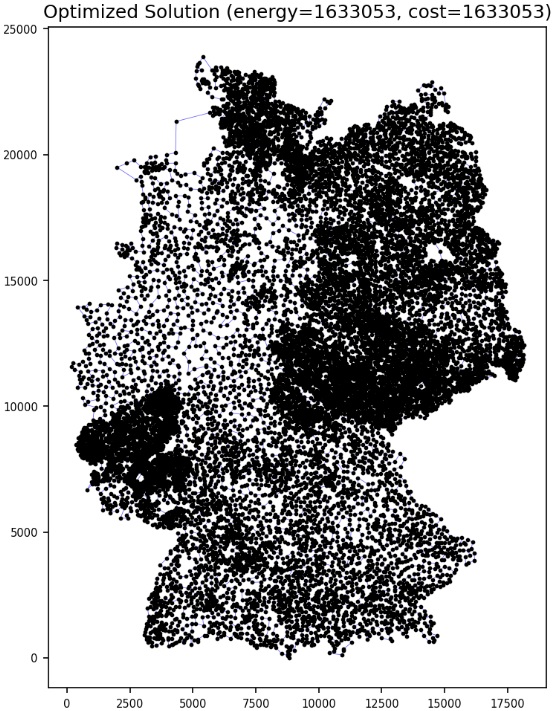}
\caption{Representative route assignment for d15112.}
\end{subfigure}\hfill
\begin{subfigure}[t]{0.48\linewidth}
\centering
\includegraphics[width=\linewidth]{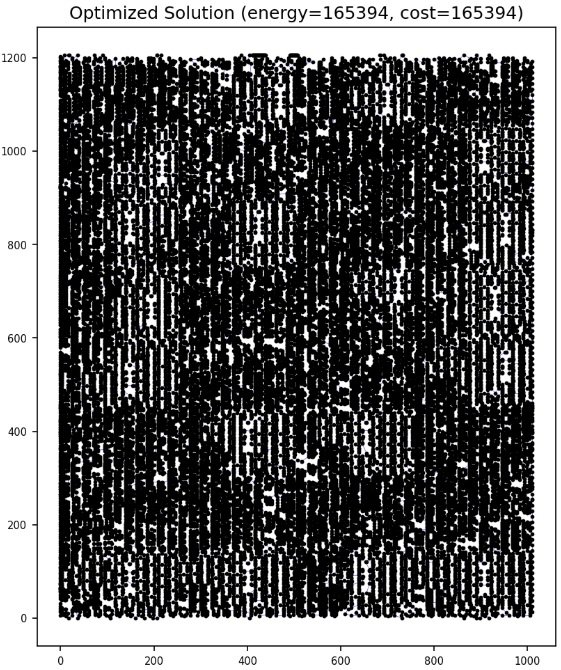}
\caption{Representative route assignment for bna56769.}
\end{subfigure}
\caption{\textbf{Solution quality in multi-GPU execution and representative routes.} Shaded regions in (a) show standard deviations across instances. Solid curves in (b) are quadratic fits to the seed-averaged instance results.(c) and (d) show obtained routes for d15112 and bna56769, respectively.}
\label{fig:abciq_scaling}
\end{figure}

Figure~\ref{fig:abciq_scaling}(a) shows the relative energy over the search iterations for TSP8000. Each curve shows the mean over 10 independently generated instances, and the shaded region shows the standard deviation. Increasing the number of compute nodes generally reduces the relative energy earlier in the search and produces a lower final value. However, adding nodes does not improve the result in every case, and the additional improvement becomes smaller at high node counts.

Figure~\ref{fig:abciq_scaling}(b) shows the final relative energy for TSP4000, TSP8000, and d15112 as a function of the number of compute nodes. For TSP4000 and TSP8000, individual markers show the results for 10 independently generated instances. For d15112, the markers show independent solver runs on the same benchmark instance. The fitted lines are included only as visual guides.
For all three problem sizes, the final relative energy generally decreases as more compute nodes are used. The decrease becomes smaller at high node counts, indicating diminishing improvements from additional resources within the evaluated search budget.
For TSP8000, sharing candidate solutions across parallel searches produces lower mean relative energy than running the searches independently. This comparison indicates that the improvement is not explained only by increasing the number of independent searches: exchanging selected candidate solutions also contributes to the result in these experiments. The benefit of sharing becomes smaller at high node counts and may depend on the problem, search budget, and solution- selection procedure.

Figures~\ref{fig:abciq_scaling}(c) and \ref{fig:abciq_scaling}(d) show representative routes obtained for d15112 and bna56769, respectively. These examples confirm that the compact model can be searched at problem sizes for which the corresponding dense coefficient table cannot be stored in available GPU memory. The displayed routes are example solutions and do not, by themselves, establish solution quality or optimality.

Taken together, the results show that the TSP formulation used in this study can be stored and evaluated at problem sizes for which the corresponding dense coefficient table cannot be stored in available GPU memory. The solver also reaches the reported solution quality, and sharing candidate solutions across parallel searches improves the mean solution quality compared with independent searches for TSP8000. Increasing the number of compute nodes generally improves solution quality, although the additional improvement becomes smaller at high node counts.
\section{Discussion}
\label{sec:discussion}
\paragraph{Representational Advantage and Scope.}
The Predicate-Based Formulation bridges the gap between memory-intensive expanded QUBO models and the rich structural semantics of original combinatorial problems. By explicitly decoupling numerical data from logical structures, the formulation preserves the original objective function while evaluating interactions purely on the fly. For problems with highly regular structures---such as the TSP evaluated here---the required storage grows linearly with $N$ rather than quadratically. This compactness allows large-scale models, which would ordinarily exceed memory limits, to be stored and evaluated entirely on a single GPU. While the exact degree of compression depends on the inherent regularity of the problem's rules, the framework offers a universal mechanism to bypass the $O(N^2)$ bottleneck whenever interactions can be compactly parameterized.

\paragraph{Implications for Local Evaluation and Search.}
Predicate-gated local evaluation ensures that evaluating a candidate move requires processing only the locally affected predicate terms, eliminating the severe memory-access overhead of dense matrix-vector operations. More importantly, because the predicates analytically preserve the problem's structural geometry (e.g., routing cycles or temporal precedence), the solver is not blind to the problem topology. This structural awareness provides a foundation for designing advanced, problem-specific neighborhood moves---such as specialized multi-variable SWAPs or sequence-preserving insertions. While the formulation itself does not automatically generate these search strategies, it provides the essential exact-evaluation canvas upon which such highly effective heuristics can be executed directly.

\paragraph{Multi-GPU Scaling via Full Model Replication.}
The compression achieved by the Predicate-Based Formulation fundamentally alters the distributed search paradigm. Because the entire model fits within local GPU memory, there is no need to partition the coefficient matrix across multiple devices. GPUs can operate independently and exchange only lightweight candidate solutions rather than massive model coefficients. As demonstrated in our ABCI-Q experiments, this architecture scales efficiently up to 1,024 GPUs. Sharing candidate solutions systematically improved the mean solution quality within a fixed iteration budget compared to independent parallel execution. While the marginal gains per node exhibit expected diminishing returns at extreme scales, the architecture confirms that massive parallelization translates directly into enhanced search capabilities.

\paragraph{Extensions to Logistics and Future Directions.}
The formulations provided for FJSSP and CVRP in the Supplementary Material demonstrate how this paradigm naturally extends to complex industrial constraints, such as vehicle capacities and route continuity. A critical next step is to evaluate the practical computational performance of these models on real-world logistics problems---particularly those involving strict customer time windows---and benchmark them against established routing methods in terms of constraint satisfaction and runtime.

Furthermore, several empirical and algorithmic directions remain open. Currently, the predicate rules and coefficients must be defined analytically by the model designer; automating the extraction of these compact representations from high-level problem descriptions is a promising avenue for future research. Additionally, dynamically adapting the structure-aware search moves based on the runtime topology of the interaction graph could further exploit the rich semantic information preserved by our formulation.

\section{Methods}
\label{sec:methods}
\textbf{Methods overview.} We first define the Predicate-Based Formulation and the optimization algorithm used in this study. Candidate moves are evaluated using predicate-gated local updates without constructing the expanded QUBO or DQM matrix. We then describe the multi-GPU extension, in which each GPU stores the complete formulation and periodically exchanges candidate solutions rather than model coefficients; objective values are either communicated or recomputed locally, depending on the communication path. Finally, we describe the GPU implementation and the experimental configuration on ABCI-Q.
This section presents the core formulation and optimization procedure. 
Formal Properties of the Predicate-Based Formulation are provided in Section~\ref{sec:appendix_formal_properties} of the Supplementary Material.
Additional problem formulations are provided in Section~\ref{sec:supp_problem_formulations} of the Supplementary Material, and local objective-difference derivations are provided in Section~\ref{sec:supp_local_eval}. 

\subsection{Predicate-Based Formulation}

\paragraph{Problem Statement and Design Philosophy}
The proposed formulation addresses general Discrete Quadratic Models (DQM) involving multi-valued decision variables. We consider an objective function defined over $n$ variables $x_i \in \mathbb{Z}_{k_i}$ (where $k_i$ denotes the domain size):
\begin{equation}
H(x) := \sum_{i=1}^n Q_i(x_i) + \sum_{1 \le i < j \le n} Q_{ij}(x_i, x_j),
\label{eq:objective}
\end{equation}
where $Q_i$ and $Q_{ij}$ denote the unary and pairwise interaction terms, respectively.

In standard QUBO and DQM formulations, structural rules (e.g., tour continuity) and numerical data (e.g., geographic distances) are irreversibly flattened into a homogeneous pairwise coefficient matrix. Expanding the multi-valued interactions $Q_{ij}$ across all possible state combinations creates an $O(N^2)$ memory explosion, where $N = \sum_{i=1}^n k_i$ is the total number of variable states. Furthermore, this homogenization erases the semantic meaning of the underlying problem, preventing the solver from exploiting known structural relations.
To eliminate this bottleneck, we explicitly decouple the interactions $Q_{ij}$ into two distinct entities:
\begin{enumerate}
    \item \textbf{Meaningful problem data ($A_{ij}$):} Compact numerical tables representing the domain data directly (such as travel distances or processing times). These scale with the natural size of the input data rather than the expanded state space.
    \item \textbf{Structural predicates ($f_{ij}$):} Reusable Boolean rules (such as adjacency $\mathbf{1}[x_j \equiv x_i + 1]$ or uniqueness $\mathbf{1}[x_i = x_j]$ used in the TSP formulation in Section~\ref{sec:tsp_formulation}) that act as logical gating conditions.
\end{enumerate}
That is, the objective in Eq.~\eqref{eq:objective} is formulated as the following decomposition:  
\begin{equation} 
    H(\boldsymbol{x}) = \sum_{i=1}^{n} Q_i(x_i) + \sum_{p\in\mathcal{P}} \sum_{1 \leq i \neq j \leq n} A_{ij}^{(p)} f_{ij}^{(p)}(x_i,x_j). \label{eq:predicate_objective} 
\end{equation} 
Here, $\mathcal{P}$ denotes the set of predicate types. Under this decoupling of QUBO coefficients, the pairwise cost between two states is not a pre-stored scalar in a massive table; it is evaluated on the fly as $A_{ij} \cdot f_{ij}(x_i, x_j)$. By evaluating only the predicates affected by a candidate move, we compute exact local objective differences without ever constructing the dense $O(N^2)$ matrix.

\subsection{Representative problem formulations}
To illustrate the representational scope of the Predicate-Based Formulation, we instantiate it for three structurally distinct combinatorial problems: the Traveling Salesperson Problem (TSP) \cite{applegate2006traveling}, the Flexible Job-shop Scheduling Problem (FJSSP) \cite{brandimarte1993routing}, and the Capacitated Vehicle Routing Problem (CVRP) \cite{toth2014vehicle}. 
The formulations demonstrate how routing adjacency, temporal precedence, resource conflicts, assignment uniqueness, and capacity consistency can be expressed through predicates and associated coefficients. 

\paragraph{Traveling Salesperson Problem (TSP)}\label{sec:tsp_formulation}
For an \(n\)-city TSP, let  $x_i \in \mathbb{Z}_{n}, (i=1,\ldots,n)$, denote the position of city \(i\) in the tour. Because each variable has \(n\) possible values, $N=n^2$.
Use the predicate types $\mathcal{P}_{\mathrm{TSP}}=\{\mathrm{adj},\mathrm{same}\}$. 
For each $(i,j)\in \mathbb Z_n \times \mathbb Z_n (i\neq j)$, define the directed adjacency predicate
\begin{equation}
f_{ij}^{(\mathrm{adj})}(x_i,x_j):=\mathbf{1}[x_j\equiv x_i+1\pmod n],\qquad A_{ij}^{(\mathrm{adj})}=d_{ij},
\end{equation}
where $d_{ij}$ is the travel cost from city $i$ to city $j$. The order of the support endpoints specifies the travel direction, allowing $d_{ij}\neq d_{ji}$ without introducing another predicate type.
To prevent two cities from occupying the same tour position, for each $(i,j)\in \mathbb Z_n \times \mathbb Z_n (i\neq j)$, define
\begin{equation} 
    f_{ij}^{(\mathrm{same})}(x_i,x_j) := \mathbf{1}[x_i=x_j], \qquad A_{ij}^{(\mathrm{same})} = \lambda_{\mathrm{same}}. 
\end{equation}

The canonical support counts each same-position penalty once. The TSP objective is
\begin{equation} 
H_{\mathrm{TSP}}(\boldsymbol{x})=\sum_{1 \leq i \neq j \leq n}d_{ij}f_{ij}^{(\mathrm{adj})}(x_i,x_j)+\lambda_{\mathrm{same}}\sum_{1 \leq i \neq j \leq n}f_{ij}^{(\mathrm{same})}(x_i,x_j).
\label{eq:tsp_predicate_objective}
\end{equation}
If all positions are distinct, $\boldsymbol{x}$ defines a tour and $H_{\mathrm{TSP}}(\boldsymbol{x})$ equals its length. Repeated positions incur the penalty $\lambda_{\mathrm{same}}$.
The derivation, local-update evaluation, and representation-size analysis are provided in Section~\ref{sec:supp_tsp} of the Supplementary Material.
The formulations for FJSSP and CVRP are provided in Section~\ref{sec:supp_fjssp} and Section~\ref{sec:supp_cvrp}, respectively.

\subsection{Predicate-Gated Local Evaluation and Structure-Aware Updates}

\subsubsection*{Predicate-Gated Local Evaluation}
The decoupled representation enables an exact and highly efficient local update procedure, which we call \emph{predicate-gated local evaluation}. In conventional solvers, evaluating a candidate move requires reading pre-computed objective differences from a dense matrix. In our formulation, the exact difference is computed directly from the affected predicates.

For a single-variable move changing $x_i$ to a candidate value $a \in \mathbb{Z}_{k_i}$, we define the objective contribution involving variable $x_i$ at value $a$ as:
\begin{equation}
\begin{aligned}
H_i(a;\boldsymbol{x}_{-i}) := Q_i(a)
&+ \sum_{p \in \mathcal{P}} \sum_{j(\neq i)=1}^n A_{ij}^{(p)} f_{ij}^{(p)}(a, x_j) \\
&+ \sum_{p \in \mathcal{P}} \sum_{j(\neq i)=1}^n A_{ji}^{(p)} f_{ji}^{(p)}(x_j, a).
\end{aligned}
\label{eq:local_contribution}
\end{equation}
Here, $\boldsymbol{x}_{-i}$ denotes the assignment of all variables other than $x_i$. The two pairwise sums account for terms where $i$ is the first and second argument, respectively.

For a current assignment $\boldsymbol{x}$, the exact objective difference for updating $x_i \to a$ is:
\begin{equation}
\Delta_i(a;\boldsymbol{x}) := H_i(a;\boldsymbol{x}_{-i}) - H_i(x_i;\boldsymbol{x}_{-i}).
\label{eq:local_difference}
\end{equation}
Because any terms not involving $x_i$ cancel in this difference, evaluation processes only the predicates incident to $x_i$. Each affected predicate is evaluated before and after the candidate move, applying its coefficient only when its Boolean value changes. By Definition~\ref{def:exact_predicate_decomposition}, the resulting objective difference is mathematically exact. This identity forms the basis of the local-update logic used in our GPU implementation, allowing the solver to generate and evaluate neighborhood moves dynamically without materializing the full objective function.

\subsubsection*{Dynamic Directed Graph and Structure-Aware Search}
At any given state $x$, the set of currently active predicates (i.e., where $f_{ij}^{(p)}(x_i, x_j) = 1$) effectively induces a dynamic directed interaction graph. In this graph, vertices represent discrete variables, and directed edges represent the active pairwise terms carrying the associated coefficients $A_{ij}^{(p)}$. The directed nature of these edges seamlessly accommodates asymmetric relations (e.g., directed travel costs or temporal precedence).

This dynamic graph interpretation highlights a profound advantage over conventional QUBO models. In a standard flattened matrix, the structural geometry of the problem is irreversibly erased. In our formulation, because the structural rules are preserved analytically in the predicates, the solver can dynamically "read" the active graph topology during the search. 

This structural awareness enables the design and execution of advanced, problem-specific neighborhood moves directly on the compact model. Consider the TSP as a concrete example: at any valid state, the active predicates naturally form a stable cycle graph (e.g., $i_1 \to i_2 \to \dots \to i_n \to i_1$). Because the solver can dynamically read this cyclic topology, natural graph operations---such as multi-variable SWAPs or sequence-preserving insertions---emerge seamlessly as guided neighborhood moves. Consequently, the ability to exploit such tailored search strategies is not an ad-hoc trick engineered solely for the TSP. Rather, it is a universal capability of the Predicate-Based Formulation, allowing any structured combinatorial problem to guide its local search efficiently by traversing its own dynamic graph.

\subsection{Optimization Algorithm and Search Dynamics}
The proposed solver embeds predicate-gated local evaluation into a parallel tempering framework. It maintains multiple candidate assignments (replicas) at different temperatures and repeatedly performs three operations:
\begin{enumerate}
    \item Proposing a local move and evaluating its exact objective difference using the affected predicate terms (Eq.~\ref{eq:local_difference}).
    \item Accepting or rejecting the move according to the Metropolis criterion based on the difference and temperature.
    \item Periodically exchanging assignments between replicas at adjacent temperatures.
\end{enumerate}
Algorithm~\ref{alg:single_gpu} summarizes this procedure.

\subsubsection*{Replica States and Move Acceptance}
The candidate assignments are represented by $n_{\mathrm{rep}}$ replicas,
\begin{equation}
R := \left\{(x_r,h_r,\tau_r)\right\}_{r=1}^{n_{\mathrm{rep}}},
\qquad h_r=H(x_r),
\label{eq:replica_population}
\end{equation}
where $x_r$, $h_r$, and $\tau_r$ are the assignment, objective value, and temperature of replica $r$, respectively. The best assignment found during the search is retained globally.

During local search (Lines~4--6 of Algorithm~\ref{alg:single_gpu}), each candidate move is evaluated using the predicate-gated logic. If a graph-aware multi-variable move is required (e.g., a swap between $x_i$ and $x_\ell$), it is decomposed into sequential single-variable updates evaluated via Eq.~\ref{eq:local_difference}:
\begin{equation} 
    \Delta_{i,\ell}^{\mathrm{swap}} = \Delta_i(x_\ell;\boldsymbol{x}) + \Delta_\ell \left( x_i;\boldsymbol{x}^{(i\leftarrow x_\ell)} \right). 
\end{equation}

\paragraph{Move acceptance.} 
Lines~7--10 of Algorithm~\ref{alg:single_gpu} accept or reject the selected move and update the replica when the move is accepted.
Specifically, \textsc{Accept} accepts the selected move for replica \(r\) with probability
\begin{equation} 
    \Pr\nolimits_{\mathrm{acc}}(\Delta_r;\tau_r) 
     = \min\left\{ 1, \exp\left(-\frac{\Delta_r}{\tau_r}\right) \right\}, \label{eq:move-acceptance} 
\end{equation}
where \(\Delta_r\) is the objective difference of the selected move and \(\tau_r\) is the temperature currently assigned to replica \(r\). Thus, a selected move with \(\Delta_r\leq 0\) is always accepted, whereas a selected move with \(\Delta_r>0\) is accepted with probability \(\exp(-\Delta_r/\tau_r)\). 
When the move is accepted, \textsc{Apply} updates the assignment, $\boldsymbol{x}_r \leftarrow \textsc{Apply}(\boldsymbol{x}_r,\mu_r^*)$.
The components modified by \textsc{Apply} depend on the move type: a single-variable move replaces one component, a swap exchanges two components, and an insertion move modifies the corresponding problem-specific assignment structure. Since \(\Delta_r\) is the exact objective difference of the applied move, the stored objective value is updated as  $h_r\leftarrow h_r+\Delta_r$.

\paragraph{Replica exchange.} 
Lines~13--15 of Algorithm~\ref{alg:single_gpu} call \textsc{ReplicaExchange} every \(t_{\mathrm{ex}}\) iterations. The function attempts exchanges between replicas assigned to adjacent temperature levels. For replicas \(r\) and \(s\), with temperatures \(\tau_r\) and \(\tau_s\) and objective values \(h_r\) and \(h_s\), respectively, the exchange is accepted with probability
\begin{equation} 
    \Pr\nolimits_{\mathrm{ex}} = \min\left\{ 1, \exp\left[ \left( \frac{1}{\tau_r} - \frac{1}{\tau_s} \right) \left( h_r - h_s \right) \right] \right\}. \label{eq:replica-exchange} 
\end{equation} 
This exchange allows assignments to move between temperature levels, supporting exploration at high temperatures and refinement at low temperatures.

Algorithm~\ref{alg:single_gpu} summarizes the optimization procedure. Each replica samples a candidate move, evaluates its exact objective difference using the affected predicate terms, and accepts or rejects the move according to Eq.~\eqref{eq:move-acceptance}. Replica updates are independent within an iteration and may therefore be executed concurrently, although concurrency is not required by the abstract algorithm. Replica exchange is performed at prescribed intervals, and the best assignment found during the search is retained throughout.

\begin{algorithm}[t]
\caption{Optimization based on the Predicate-Based Formulation.}
\label{alg:single_gpu}
\begin{algorithmic}[1]
\Require An instance $F'$, a replica set $R = \{(\boldsymbol{x}_r, h_r, \tau_r)\}_{r=1}^{n_{\mathrm{rep}}}$, local search budget $L_{\mathrm{b}}$, replica-exchange interval $t_{\mathrm{ex}}$
\Ensure updated replica set $R$, best assignment $x_{\mathrm{best}}$
\State $\boldsymbol{x}_{\mathrm{best}} \leftarrow \textsc{Best}(R)$ \Comment{lowest-objective assignment}
\For{$t \leftarrow 1$ to $L_{\mathrm{b}}$}
    \For{$r \leftarrow 1$ to $n_{\mathrm{rep}}$}
        \State $(\boldsymbol{x}_r, h_r, \tau_r) \leftarrow R(r)$
        \State $\mu^*_r \in  arg\,min_{\mu} \Delta(\mu;\boldsymbol{x}_r)$, \quad $\Delta_r \leftarrow \Delta(\mu^*_r;\boldsymbol{x}_r)$ \Comment{generate candidate moves}
        \If{\(\textsc{Accept}(\Delta_r,\tau_r)\)}
            \State $\boldsymbol{x}_r \leftarrow \textsc{Apply}(\boldsymbol{x}_r, \mu^*_r)$ \Comment{apply the accepted move}
            \State $h_r \leftarrow h_r + \Delta_r$
        \EndIf
        \State $R(r) \leftarrow (\boldsymbol{x}_r, h_r, \tau_r)$
    \EndFor
    \If{$t \bmod t_{\mathrm{ex}} = 0$}
        \State $R \leftarrow \textsc{ReplicaExchange}(R)$ \Comment{neighboring PT replicas}
    \EndIf
    \State $\boldsymbol{x}_{\mathrm{best}} \leftarrow \textsc{Best}(\boldsymbol{x}_{\mathrm{best}}, R)$ \Comment{update incumbent}
\EndFor
\State \Return $(R, \boldsymbol{x}_{\mathrm{best}})$
\end{algorithmic}
\end{algorithm}

\subsection{Multi-GPU Distributed Search via Model Full Replication}
Because the Predicate-Based Formulation compresses the model memory to $O(N)$, an entire large-scale instance can fit within the local memory of a single GPU. This completely eliminates the need to partition the coefficient matrix across devices, allowing Algorithm~\ref{alg:multi-gpu} to coordinate multiple independent GPU-local searches with minimal communication overhead.

Algorithm~\ref{alg:multi-gpu} coordinates these multiple GPU-local searches on the same problem. Each GPU stores a complete local copy of $F'$ and maintains its own replica set. The procedure repeats four steps: 
\begin{itemize} 
    \item Each GPU executes Algorithm~\ref{alg:single_gpu} for a prescribed local search budget. 
    \item Each GPU selects a bounded set of assignments for exchange, denoted as the \textit{donor set}. 
    \item The GPUs exchange the selected assignments and inject received assignments into their local replica sets. 
    \item Each GPU recomputes the objective values and rebuilds the caches required to resume local search. 
\end{itemize} 
Each repetition of these four steps constitutes a migration round. The boundary between local search and assignment selection is referred to as a \textit{migration boundary}.
We refer to the periodic selection, exchange, and injection of assignments as \textit{island fusion}. 
Only assignments and, depending on the communication path, their objective values are exchanged; the instance remains stored locally on each GPU. 
After the prescribed migration rounds, the best assignment found across all GPUs is returned.

Lines~6--9 of Algorithm~\ref{alg:multi-gpu} perform the local search and select assignments for inter-GPU exchange. 
For each GPU \(w\), Algorithm~\ref{alg:single_gpu} updates the local replica set \(R_w\) for \(L_{\mathrm{b}}\) iterations. 
After the local search, \textsc{SelectForExchange} selects at most \(K\) high-quality assignments from \(R_w\), using a diversity criterion as a selection preference and filling any remaining positions from the ranked candidates without enforcing that criterion. The resulting donor set may therefore contain repeated assignments.

Line~10 of Algorithm~\ref{alg:multi-gpu} calls \textsc{Exchange} to communicate the selected donor sets between GPUs. 
Specifically, \textsc{Exchange} maps the donor sets to the received sets: 
\(
    \{S_w\}_{w\in W} = \textsc{Exchange} \left( \{S_w\}_{w\in W} \right). 
\)
Each communicated donor contains an assignment of $n$ variable values. Node-local exchange communicates donor assignments, and the receiver recomputes objective values locally after injection; inter-node elite publication additionally communicates the associated objective values. Since each donor set contains at most $K$ donors, its payload requires $O(Kn)$ memory.

Lines~11--15 of Algorithm~\ref{alg:multi-gpu} incorporate the received assignments into the local searches. 
For each GPU \(w\), \textsc{Inject} replaces selected assignments in \(R_w\) with assignments from \(S_w\), according to the injection policy:
\( 
    R_w \leftarrow \textsc{Inject} \left( R_w, S_w \right). 
\) 
The injected assignments retain or receive temperature assignments according to the specified injection policy.

After injection, \textsc{Refresh} recomputes the objective values and reconstructs any predicate-dependent caches required to resume the local search: 
\( 
    R_w \leftarrow \textsc{Refresh}(F',R_w). 
\) 
This refresh is performed locally using the formulation stored on GPU \(w\). The best assignment found on that GPU is then updated before the next migration round.

\begin{algorithm}[t]
\caption{Multi-GPU extension of Algorithm~\ref{alg:single_gpu}.}\label{alg:multi-gpu}
\begin{algorithmic}[1]
\Require An instance $F'$, a set of GPUs $W$, temperatures $\{\tau_r\}_{r=1}^{n_{\mathrm{rep}}}$, local search budget $L_{\mathrm{b}}$ per migration round, migration rounds $n_{\mathrm{mig}}$, maximum donor-pool size $K$
\Ensure global best assignment $x^{\star}$
\For{$w \in W$}
    \State $R_w \leftarrow \textsc{InitializeReplicas}(F')$ \Comment{initialize a local replica set}
    \State $x_w^{\mathrm{best}} \leftarrow \textsc{Best}(R_w)$
\EndFor
\For{$c \leftarrow 1$ to $n_{\mathrm{mig}}$}
    \For{$w \in W$}
        \State $(R_w, x_w^{\mathrm{best}}) \leftarrow$ call Algorithm~\ref{alg:single_gpu}$(F', R_w, \{\tau_r\}_{r=1}^{n_{\mathrm{rep}}}, L_{\mathrm{b}})$ \Comment{execute the local search}
        \State \(S_w \leftarrow \textsc{SelectForExchange}(R_w,K)\) \Comment{select bounded, diverse assignments}
    \EndFor
    \State $\{S_w\}_{w\in W} \leftarrow \textsc{Exchange} \left( \{S_w\}_{w\in W} \right)$
    \For{$w \in W$}
        \State $R_w \leftarrow \textsc{Inject}(R_w, S_w)$ \Comment{insert received states}
        \State $R_w \leftarrow \textsc{Refresh}(F', R_w)$ \Comment{recompute local objectives and predicate-dependent caches}
        \State $x_w^{\mathrm{best}} \leftarrow \textsc{Best}(x_w^{\mathrm{best}}, R_w)$
    \EndFor
\EndFor
\State $x^{\star} \leftarrow \textsc{GlobalBest}(\{x_w^{\mathrm{best}}\}_{w \in W})$ \Comment{reduce the best state across GPUs}
\State \Return $x^{\star}$
\end{algorithmic}
\end{algorithm}
The multi-GPU layer does not modify the candidate generation, predicate-gated local evaluation, move acceptance, or local replica exchange defined in Algorithm~\ref{alg:single_gpu}. It coordinates only local-search execution, donor selection, inter-GPU exchange, state injection, local refresh, and global-best reduction. Between migration boundaries, the local search and subsequent refresh operations on different GPUs are independent and may be executed concurrently.

In the experiments, this abstraction is instantiated on ABCI-Q by assigning one local search process to each GPU and organizing the GPUs hierarchically within and across compute nodes. Each GPU executes the local search using the compact predicate-based representation. 

\subsection{Implementation overview}
The proposed solver was implemented on GPUs, with candidate moves evaluated in parallel using the affected predicate terms. The implementation supports problem-specific neighborhoods and employs auxiliary data structures to accelerate local evaluation. Each parallel search process was assigned to a single GPU. The experiments were conducted on NVIDIA H100 GPUs using ABCI-Q. Hardware configurations and experimental settings are provided in Section~\ref{sec:supp_instances} of the Supplementary Material.

\section*{Acknowledgements}
H.I. et al. thank Miho Ito, Naoki Kurimoto, and Shigeki Komine for their support on this project. This work was supported by computational resources of the Quantum-AI Hybrid Computing Infrastructure (ABCI-Q), awarded under the “ABCI-Q Grand Challenge” Program of the National Institute of Advanced Industrial Science and Technology (AIST).

\section*{Author contributions statement}
H.I. conceived the initial idea (Predicate-based Formulation), developed the theoretical framework, managed the overall project, and wrote the manuscript. S.S. supervised the overall software implementation and developed the single-GPU prototype. Te.S. implemented the method on a multi-node GPU supercomputer and executed the ABCI-Q experiments. Y.K. collaborated with S.S. on the single-GPU implementation. T.U. executed ABCI-Q experiments alongside Te.S. Ta.S. improved the single-GPU implementation. T.K. acquired benchmark data under the direction of S.S. and Y.K. A.A.K. acquired benchmark data under the direction of R.H. and D.H. A.M. contributed partially to the conceptualization of the proposed idea. D.H. co-wrote the manuscript and led the D.H. team. K.S. supervised the K.S. team’s implementation and execution. R.H. directed the data acquisition process in the D.H. team. All authors reviewed and approved the final manuscript.

\bibliography{sample}

\clearpage
\appendix
\section{Supplementary material}

\subsection{Formal Properties and Storage Complexity of the Predicate-Based Formulation}
\label{sec:appendix_formal_properties}

This section provides the formal proofs regarding the existence of exact predicate decompositions and establishes the rigorous conditions under which the representation size is reduced to $O(N)$.

\subsubsection{Existence of Exact Predicate Decomposition}
\paragraph{Problem statement.}
Consider \(n\) discrete variables \(x_i \in \mathbb{Z}_{k_i}, \mathbb{Z}_{k_i}:=\{0,1,\ldots,k_i-1\}\), for each \(i=1,\ldots,n. \)
Define \(N:=\sum_{i=1}^{n} k_i\) as the total number of possible values across all variables, and \(\bar{k}:=\frac{N}{n}\) as the average number of possible values per variable.
The objective function is 
\begin{equation} 
    H(x) := \sum_{i=1}^{n} Q_i(x_i) + \sum_{(i,j)\in E} Q_{ij}(x_i,x_j), \label{eq:objective} 
\end{equation} 
where \(Q_i\) and \(Q_{ij}\) are unary and pairwise terms, respectively, and \(E\) is the set of interacting ordered variable pairs with distinct indices.
The aim is to find \(x^\star \in \operatorname*{arg\,min}_{x} H(x)\).
Let $F$ denote an instance of the problem, which includes the set of variables, the domains \(\mathbb{Z}_{k_i}\), the unary terms \(Q_i\), the pairwise terms \(Q_{ij}\), and the set of interacting pairs \(E\), that is, $F := (\{x_i\}_{i=1}^n, \{\mathbb{Z}_{k_i}\}_{i=1}^n, \{Q_i\}_{i=1}^n, \{Q_{ij}\}_{(i,j)\in E}, E)$.

\paragraph{Predicates and exact decomposition.}
A predicate $f_{ij}^{(p)}:\mathbb{Z}_{k_i}\times\mathbb{Z}_{k_j}\rightarrow\{0,1\}$
returns 1 if the structural condition of type $p$ holds for the ordered pair of values $(a,b)$, and 0 otherwise.
The associated coefficient $A_{ij}^{(p)}$ specifies the contribution added to the objective when the predicate is satisfied. The contribution may represent either an objective cost or a penalty for a constraint violation.

Let $\mathcal{P}$ denote the set of predicate types. For each $p\in\mathcal{P}$, let
\begin{equation}
E^{(p)}\subseteq\{(i,j):i,j\in\{1,\ldots,n\},\ i\neq j\}
\label{eq:predicate_support}
\end{equation}
denote the support of predicate type $p$ as a set of ordered variable pairs. For $(i,j)\in E^{(p)}$, the predicate is evaluated as $f_{ij}^{(p)}(x_i,x_j)$, with $x_i$ and $x_j$ as its first and second arguments, respectively. A variable pair may belong to the supports of multiple predicate types. For symmetric interactions, a canonical ordering such as $i<j$ may be used so that each variable pair appears only once in the corresponding support; ordered pairs do not require storing both orientations.
The interaction support is the union of the predicate-type supports:
\begin{equation}
E=\bigcup_{p\in\mathcal{P}}E^{(p)}.
\label{eq:interaction_support_union}
\end{equation}
Each pair appears once in $E$, even if it belongs to several predicate-type supports. Zero coefficients may be retained formally, for example when defining a common support for a structured problem family, but their terms can be omitted from storage and evaluation. Explicit term-storage counts below concern nonzero stored terms; counting the full formal supports gives a conservative upper bound.

\begin{definition}[Exact predicate decomposition]\label{def:exact_predicate_decomposition}
A predicate decomposition is exact if
\begin{equation} 
  Q_{ij}(a,b) = \sum_{p:(i,j)\in E^{(p)}} A_{ij}^{(p)} f_{ij}^{(p)}(a,b)
  \label{eq:exact_predicate_decomposition}
\end{equation} 
holds for every \((i,j)\in E\) and every \((a,b)\in\mathbb{Z}_{k_i}\times\mathbb{Z}_{k_j}\).
\end{definition}

Using an exact predicate decomposition, the objective in Eq.~\eqref{eq:objective} can be written as 
\begin{equation} 
    H(\boldsymbol{x}) = \sum_{i=1}^{n} Q_i(x_i) + \sum_{p\in\mathcal{P}} \sum_{(i,j)\in E^{(p)}} A_{ij}^{(p)} f_{ij}^{(p)}(x_i,x_j). \label{eq:predicate_objective} 
\end{equation} 
This expression is an exact rewriting of the original objective. If a pair belongs to multiple supports, each predicate contribution is added separately. It therefore preserves the objective value of every assignment.
Consequently, the objective-value difference between the current and updated assignments is identical under the original and predicate-based representations.

\paragraph{Existence and compression.} 
Any pairwise interaction table admits an exact predicate decomposition. For each ordered pair of values $(a',b')$, define
\begin{equation} 
    f_{ij}^{(a',b')}(a,b) := 
    \begin{cases} 1, & (a,b)=(a',b'),\\ 0, & \text{otherwise}. 
    \end{cases} \label{eq:state_pair_indicator} 
\end{equation} 
Setting $A_{ij}^{(a',b')}=Q_{ij}(a',b')$ reproduces $Q_{ij}$ exactly. 
Equivalently, each value-pair indicator can be treated as a predicate type whose support contains the corresponding ordered variable pair. 
This construction requires one predicate term for each entry of the original pairwise interaction tables and therefore provides no compression. Compression requires an exact decomposition whose total description size, including predicate supports, coefficients, and evaluation data, is smaller than that of the original pairwise interaction tables.

\paragraph{Local objective evaluation.} 
For a single-variable update, all terms that do not involve the updated variable cancel in the objective difference. The difference can therefore be evaluated using only the predicate terms involving that variable. Let $D_i$ denote the total number of such terms for variable $x_i$. If each predicate and its associated contribution can be evaluated in constant time, evaluating one candidate update of variable $x_i$ requires $O(D_i)$ predicate evaluations.

\subsubsection{Storage Complexity of Predicate Decomposition}
\paragraph{Representation size.}
 Let \(C_{\mathrm{exp}} := \sum_{(i,j)\in E} k_i k_j \) denote the number of entries in the explicitly stored pairwise interaction tables.
 Let \(C_{\mathcal{P}}\) denote the description size of an exact predicate decomposition, including its predicate rules, associated coefficients, support information, and parameters required for evaluation. 
 
 If the unary terms require \(U\) storage, the explicit and predicate-based representations require 
\begin{equation} 
    S_{\mathrm{explicit}} = \Theta\!\left(U+C_{\mathrm{exp}}\right), \qquad S_{\mathrm{PBF}} = O\!\left(U+C_{\mathcal{P}}\right), \label{eq:representation_size} 
\end{equation} 
respectively. 
The bound $U=O(N)$ conservatively assumes explicitly stored unary values. Unary terms generated exactly from reusable rules may require less storage, but this additional reduction is not assumed here.

\begin{assumption}[Compact exact predicate description] \label{ass:compact_exact_description} 
    The pairwise interactions admit an exact predicate decomposition whose total description size satisfies 
    \(
        C_{\mathcal{P}} = O(N). \label{eq:compact_predicate_description} 
    \) 
\end{assumption}

\paragraph{A sufficient condition for dense support.} 
For each $p\in\mathcal{P}$, the support $E^{(p)}$ is fixed by the formulation and does not depend on the current assignment.
If each supported predicate term requires $O(1)$ storage for its coefficient and support information, then the total storage required by the supported terms is $O\left( \sum_{p\in\mathcal{P}} |E^{(p)}| \right).$
Suppose that $|\mathcal{P}|=O(1)$ and that each support satisfies $|E^{(p)}|=O(n^2)$. Then $\sum_{p\in\mathcal{P}} |E^{(p)}| = O(n^2).$ 
If the reusable predicate rules and their evaluation parameters require $O(N)$ storage, and the average number of possible values per variable satisfies $\bar{k}=\Omega(n)$, then
\(
    N=n\bar{k}=\Omega(n^2).
\)
Consequently, the support storage is $O(n^2)=O(N)$, and the total predicate-description size satisfies $C_{\mathcal{P}}=O(N)$. Thus, Assumption~\ref{ass:compact_exact_description} holds. The large-domain condition is sufficient for formulations with dense supports but is not required for exact decomposition or for linear storage in formulations with sparse supports.

\subsection{Representative Problem Formulations}
\label{sec:supp_problem_formulations}
In the supports below, problem-specific variable labels stand for distinct global variable indices. Heterogeneous labels such as $x_i$, $y_j$, $s_{ji}$, and $C$ identify variables, not their assigned values, when used as support endpoints. A fixed one-to-one relabeling recovers the integer-index convention of Eq.~\eqref{eq:predicate_support}. Unary terms are not included in these pairwise supports.
This section instantiates the Predicate-Based Formulation for several combinatorial problems. Each example specifies its variables, predicates, objective, feasibility conditions, local evaluation, and representation size. These formulations illustrate representational applicability; computational performance is evaluated only for TSP.

\paragraph{Representation-size convention.}
For each formulation, $C_{\mathrm{exp}}$ counts the entries in the explicitly materialized pairwise interaction tables, whereas $C_{\mathcal{P}}$ counts the predicate rules, associated coefficients, support information, and problem parameters required for exact evaluation. Shared data are counted once. These quantities count representation elements rather than implementation-dependent bytes.


\subsubsection{Traveling Salesperson Problem}
\label{sec:supp_tsp}
\paragraph{Problem and state representation.}
The TSP formulation is presented in Section~\ref{sec:tsp_formulation} of the main text and is not repeated here.

\paragraph{Exactness and feasibility.}
If all positions $x_i$ are distinct, the assignment is a permutation of $\mathbb{Z}_{n}$, the penalty term vanishes, and the adjacency term equals the length of the corresponding directed Hamiltonian cycle. Conversely, any repeated position activates at least one same-position predicate. Choosing $\lambda_{\mathrm{same}}$ sufficiently large relative to the range of travel costs over the specified domains makes every global minimizer penalty-free and therefore a valid TSP tour.

\paragraph{Predicate-gated local evaluation.}
For a single-position update, only predicate terms involving the modified city need to be reconsidered. The exact objective difference is computed using the single-variable procedure in Section~\ref{sec:supp_single_update}. A swap can be evaluated as two sequential single-variable updates, with the second evaluated after the first has been applied, as described in Section~\ref{sec:supp_swap_update}.

For a permutation-preserving insertion, consider the directed tour segments $a\to u\to b$ and $c\to d$. Removing city $u$ from between $a$ and $b$ and inserting it between $c$ and $d$ removes the arcs $(a,u),(u,b),(c,d)$ and adds $(a,b),(c,u),(u,d)$. For distinct affected arcs and $u\notin\{a,b,c,d\}$, the exact travel-cost difference is
\begin{equation} 
    \Delta_{\mathrm{ins}} = d_{ab}+d_{cu}+d_{ud} -d_{au}-d_{ub}-d_{cd}. 
\end{equation}
Equivalently, with $\mathcal{E}_{\mathrm{old}}=\{(a,u),(u,b),(c,d)\}$ and $\mathcal{E}_{\mathrm{new}}=\{(a,b),(c,u),(u,d)\}$,
\begin{equation}
\Delta_{\mathrm{ins}} = \sum_{(i,j)\in\mathcal{E}_{\mathrm{new}}} d_{ij} - \sum_{(i,j)\in\mathcal{E}_{\mathrm{old}}} d_{ij}.
\end{equation}
This calculation uses the changed adjacency contributions without reconstructing the expanded interaction table. The same-position penalty is unchanged because the insertion preserves the permutation. Boundary and adjacent insertion cases require the actual removed and added arcs to be identified without double counting. The constant-size distance calculation concerns the objective difference only; updating a position-based state representation may require changing the positions of multiple cities.

\paragraph{Representation size.}
There are two predicate types, with $|E^{(\mathrm{adj})}|=n(n-1)$ and $|E^{(\mathrm{same})}|=\binom{n}{2}$. The ordered adjacency support contains the same number of travel terms as two directional terms for each canonical city pair, since $2\binom{n}{2}=n(n-1)$; the same-position support counts each unordered pair once. Under the representation-size convention stated above, the explicitly materialized pairwise tables contain $C_{\mathrm{exp}}^{\mathrm{TSP}}=\Theta(n^4)=\Theta(N^2)$ entries. The predicate-based description stores the $\Theta(n^2)$ distance coefficients, the same-position penalty coefficient, and two reusable predicate rules. Hence, $C_{\mathcal{P}}^{\mathrm{TSP}}=\Theta(n^2)=\Theta(N)$, which reduces the representation size from quadratic to linear in $N$. These counts concern representation elements; the byte-level footprint additionally depends on coefficient precision, index representation, memory alignment, and runtime data structures.

\subsubsection{Flexible Job-Shop Scheduling Problem} \label{sec:supp_fjssp} 
\paragraph{Problem and state representation.} 
An FJSSP instance specifies a set of jobs, the ordered operations of each job, a set of machines $\mathcal{M}$, the eligible-machine set $\mathcal{M}_u\subseteq\mathcal{M}$ for each operation $u$, and the processing time $p_u(m)$ of operation $u$ on each eligible machine $m\in\mathcal{M}_u$.
Let $\mathcal{O}$ denote the set of all operations, where $u=(i,a)\in\mathcal{O}$ represents the $a$-th operation of job $i$. The precedence relation $E_{\mathrm{prec}}\subseteq\mathcal{O}\times\mathcal{O}$ is specified by the job routes, with $(u,v)\in E_{\mathrm{prec}}$ indicating that operation $u$ must finish before operation $v$ starts.
The objective is to assign a machine and start time to every operation so as to minimize the makespan, subject to job precedence, machine eligibility, and non-overlapping execution on each machine.
To represent the makespan, introduce an auxiliary variable
\begin{equation}
C\in\{0,\ldots,C_{\mathrm{ub}}\},
\end{equation}
where $C_{\mathrm{ub}}$ is a known upper bound on the completion time of every operation. Its unary contribution is
\begin{equation}
Q_C(C)=C.
\end{equation}
Consistency with the operation completion times is enforced by the pairwise predicates below.

\paragraph{Objective and predicates.} 
For every precedence pair $(u,v)\in E_{\mathrm{prec}}$, where operation $u$ must finish before operation $v$ starts, define 
\begin{equation} 
    f_{uv}^{(\mathrm{prec})}(x_u,x_v) 
    = \mathbf{1} \left[ t_v<t_u+p_u(m_u) \right], 
    \qquad A_{uv}^{(\mathrm{prec})} = \lambda_{\mathrm{prec}}>0. 
\end{equation} 
For every operation pair $(u,v)\in E_{\mathrm{conf}:=\{(u,v): u<v,\ \mathcal{M}_u\cap\mathcal{M}_v\neq\emptyset\}}$ that can be assigned to at least one common machine, define the machine-conflict predicate 
\begin{equation} 
        f_{uv}^{(\mathrm{conf})}(x_u,x_v) 
        = \mathbf{1}[m_u=m_v]\, \mathbf{1} \left[ t_u<t_v+p_v(m_v) \right] \mathbf{1} \left[ t_v<t_u+p_u(m_u) \right], \qquad 
        A_{uv}^{(\mathrm{conf})} = \lambda_{\mathrm{conf}}>0. 
\end{equation} 

For each operation $u \in \mathcal{O}$, define 
\begin{equation} 
    f_{uC}^{(\mathrm{mk})}(x_u,C) = \mathbf{1} \left[ t_u+p_u(m_u)>C \right], \qquad A_{uC}^{(\mathrm{mk})} = \lambda_{\mathrm{mk}}. 
\end{equation}


The resulting penalized objective is 
\begin{equation} 
    \begin{aligned} 
        H_{\mathrm{FJSSP}}(\boldsymbol{x},C) = C 
        &\quad+ \lambda_{\mathrm{prec}} \sum_{(u,v)\in E_{\mathrm{prec}}} f_{uv}^{(\mathrm{prec})}(x_u,x_v) \\ 
        &\quad+ \lambda_{\mathrm{conf}} \sum_{(u,v)\in E_{\mathrm{conf}}} f_{uv}^{(\mathrm{conf})}(x_u,x_v) \\ 
        &\quad+ \lambda_{\mathrm{mk}} \sum_{u\in\mathcal{O}} f_{uC}^{(\mathrm{mk})}(x_u,C). 
    \end{aligned} \label{eq:fjssp_predicate_objective} 
\end{equation}
The operation-variable domains enforce machine eligibility, while the precedence and conflict predicates enforce schedule feasibility. The makespan variable and the operation--makespan predicates represent the makespan-minimization objective.

\paragraph{Exactness and feasibility.}
An assignment with zero total penalty assigns every operation to an eligible machine, satisfies every precedence relation, and contains no temporal overlap between operations assigned to the same machine. 
For a feasible assignment, all penalty terms vanish, and $H_{\mathrm{FJSSP}}(\boldsymbol{x},C)=C$. Minimizing the objective therefore minimizes the makespan over the feasible schedules. The penalty coefficients must be sufficiently large to ensure that no reduction in $C$ obtained by violating a constraint can compensate for the resulting penalty.

\paragraph{Predicate-gated local evaluation.} The exact objective difference is computed from the affected terms using the procedure described in Section~\ref{sec:supp_local_eval}. Changing the value of operation variable $x_u$ from $(t_u,m_u)$ to $(t_u',m_u')$ affects only the precedence predicates incident to $u$, the conflict predicates connecting $u$ to operations with which it can share a machine, and the makespan predicate $f_{uC}^{(\mathrm{mk})}(x_u,C)$. Processing times and eligible-machine sets are accessed as problem parameters rather than represented by expanded time--machine interaction tables.
Changing the makespan variable $C$ affects its unary contribution $Q_C(C)$ and the makespan predicates $f_{uC}^{(\mathrm{mk})}(x_u,C)$ for all $u\in\mathcal{O}$.

\paragraph{Representation size.}
Let
\(
n_{\mathrm{op}}
:=
|\mathcal{O}|.
\)
Operation $u$ has
$k_u
=
T|\mathcal{M}_u|
\leq
Tn_{\mathrm{mach}}$
possible values, and the auxiliary makespan variable has
$
k_C
=
C_{\mathrm{ub}}+1
$
possible values. Under the representation-size convention stated above,
the explicitly materialized pairwise tables require
\begin{equation}
\begin{aligned}
C_{\mathrm{exp}}^{\mathrm{FJSSP}}
&=
\sum_{(u,v)\in E_{\mathrm{prec}}\cup E_{\mathrm{conf}}}
k_u k_v
+
\sum_{u\in\mathcal{O}}
k_u k_C.
\end{aligned}
\label{eq:fjssp_explicit_size}
\end{equation}
The first term accounts for the precedence and machine-conflict
interactions, whereas the second accounts for the interactions between
the operation variables and the makespan variable.

Under the conservative bounds
$k_u\leq Tn_{\mathrm{mach}}$ and
$|E_{\mathrm{prec}}\cup E_{\mathrm{conf}}|
=O(n_{\mathrm{op}}^2)$,
Eq.~\eqref{eq:fjssp_explicit_size} gives
\begin{equation}
C_{\mathrm{exp}}^{\mathrm{FJSSP}}
=
O\left(
n_{\mathrm{op}}^2T^2n_{\mathrm{mach}}^2
+
n_{\mathrm{op}}Tn_{\mathrm{mach}}C_{\mathrm{ub}}
\right).
\end{equation}
When the conflict support is dense and the operation--operation tables
dominate, this becomes
\begin{equation}
C_{\mathrm{exp}}^{\mathrm{FJSSP}}
=
\Theta\left(
n_{\mathrm{op}}^2T^2n_{\mathrm{mach}}^2
\right).
\end{equation}

The predicate-based representation stores the precedence and conflict
supports, their coefficients, the operation--makespan predicates, and
the processing-time and machine-eligibility data. Its description size
is
\begin{equation}
C_{\mathcal{P}}^{\mathrm{FJSSP}}
=
O\left(
|E_{\mathrm{prec}}|
+
|E_{\mathrm{conf}}|
+
n_{\mathrm{op}}
+
\sum_{u\in\mathcal{O}}
|\mathcal{M}_u|
\right).
\label{eq:fjssp_predicate_size}
\end{equation}
Since the precedence support contains $O(n_{\mathrm{op}})$ pairs and the conflict support contains at most $O(n_{\mathrm{op}}^2)$ pairs, the predicate-description size satisfies \begin{equation} C_{\mathcal{P}}^{\mathrm{FJSSP}} = O\left( n_{\mathrm{op}}^2 + n_{\mathrm{op}}n_{\mathrm{mach}} \right). \end{equation}

\subsubsection{Capacitated Vehicle Routing Problem}\label{sec:supp_cvrp}
\paragraph{Problem and state representation.}
A CVRP instance consists of a set of customers $\mathcal{C}$, a depot, a fleet of vehicles $\mathcal{V}$ with capacities $Q_v$, customer demands $q_c$, and travel costs $d_{ab}$ between locations.
The objective is to determine a route for each vehicle that minimizes the total travel cost while ensuring that every customer is visited exactly once, each route starts and ends at the depot, and vehicle capacities are respected.

Let $\mathcal{C}=\{1,\ldots,n_{\mathrm{cust}}\}$ be the customer set, with depot node $0$. Customer $c$ has positive integer demand $q_c$, and $d_{ab}\ge 0$ is the travel cost from node $a$ to node $b$, with $d_{aa}=0$. Let $\mathcal{V}=\{1,\ldots,n_{\mathrm{veh}}\}$ be the vehicle set. Vehicle $v\in\mathcal{V}$ has positive integer capacity $Q_v$. Each route has at most $L$ customer positions; taking $L=n_{\mathrm{cust}}$ avoids restricting route length beyond the number of customers. Empty routes are allowed, so $n_{\mathrm{veh}}$ specifies the available fleet rather than requiring exactly $n_{\mathrm{veh}}$ nonempty routes. Define the vehicle-position index set $\mathcal{S}=\{(v,\ell):v\in\mathcal{V},\ 1\le\ell\le L\}$. Each position has one discrete variable
\begin{equation}
x_{v,\ell}=(c_{v,\ell},b_{v,\ell})\in \{(0,0)\}\cup\bigl(\mathcal{C}\times\{0,\ldots,Q_v\}\bigr),
\end{equation}
where $c_{v,\ell}$ is the customer number assigned to the $\ell$-th visit of vehicle $v$ and $b_{v,\ell}$ is the cumulative demand after that visit. The value $c_{v,\ell}=0$ denotes an unused position, not a depot visit; the depot is represented through boundary cost terms. For an unused position, the load is fixed to zero by the variable's domain. The number of possible values per position and their total across all variables are
\begin{equation}
k_v=1+n_{\mathrm{cust}}(Q_v+1),
\qquad
N=L\sum_{v=1}^{n_{\mathrm{veh}}}k_v
\end{equation}
possible values per position and across all variables, respectively. Capacity is enforced by the bounded load domain together with the initial-load and load-transition predicates below. Noninteger demands require a specified exact scaling or a different load domain; arbitrary rounding would change the problem.

\paragraph{Travel contributions.}
Write $x_s=(c_s,b_s)$ for a position $s:=(v,\ell)\in\mathcal{S}$, and let
\begin{equation}
\mathcal{B}=\{((v,\ell),(v,\ell+1)):1\le v\le n_{\mathrm{veh}},\ 1\le\ell<L\}
\end{equation}
be the directed consecutive-position support. For each $(s,t)\in\mathcal{B}$, define customer-pair-indexed predicates
\begin{equation}
f_{st}^{(a,b)}(x_s,x_t)=\mathbf{1}[c_s=a]\,\mathbf{1}[c_t=b],\qquad a,b\in\mathcal{C},
\end{equation}
with associated coefficients $A_{st}^{(a,b)}=d_{ab}$, independent of the selected values. The travel contribution between consecutive nonempty positions is therefore
\begin{equation}
Q_{st}^{\mathrm{arc}}(x_s,x_t)=\sum_{a,b\in\mathcal{C}} d_{ab} f_{st}^{(a,b)}(x_s,x_t).
\end{equation}
A return to the depot after position $s$ is represented by
\begin{equation}
f_{st}^{\mathrm{ret},a}(x_s,x_t)=\mathbf{1}[c_s=a]\,\mathbf{1}[c_t=0],
\qquad
Q_{st}^{\mathrm{ret}}=\sum_{a\in\mathcal{C}} d_{a0} f_{st}^{\mathrm{ret},a}.
\end{equation}
Departure and terminal return are unary contributions,
\begin{equation}
Q_{v,1}^{\mathrm{dep}}(x_{v,1})=\sum_{a\in\mathcal{C}} d_{0a}\mathbf{1}[c_{v,1}=a],
\qquad
Q_{v,L}^{\mathrm{end}}(x_{v,L})=\sum_{a\in\mathcal{C}} d_{a0}\mathbf{1}[c_{v,L}=a].
\end{equation}
The travel objective is
\begin{equation}
H_{\mathrm{travel}}(\boldsymbol{x})=\sum_v\left(Q_{v,1}^{\mathrm{dep}}(x_{v,1})+Q_{v,L}^{\mathrm{end}}(x_{v,L})\right)+\sum_{(s,t)\in\mathcal{B}}\left(Q_{st}^{\mathrm{arc}}(x_s,x_t)+Q_{st}^{\mathrm{ret}}(x_s,x_t)\right).
\end{equation}
For $L=1$, departure and terminal return both apply to the same variable, and for an empty route both are zero. The indexed decomposition establishes exact correspondence with the general predicate formulation; it does not require enumerating all customer pairs during each evaluation, because an evaluator can select the applicable coefficient from the current customer values.

\paragraph{Exactly-once customer visits.}
For each customer $c$, let $z_{s,c}=\mathbf{1}[c_s=c]$. The visit penalty is
\begin{equation}
H_{\mathrm{visit}}(\boldsymbol{x})=\lambda_{\mathrm{visit}}\sum_{c\in\mathcal{C}}\left(1-\sum_{s\in\mathcal{S}}z_{s,c}\right)^2.
\end{equation}
Because $z_{s,c}^2=z_{s,c}$, this expands exactly as
\begin{equation}
H_{\mathrm{visit}}(\boldsymbol{x})=\lambda_{\mathrm{visit}}n_{\mathrm{cust}}-\lambda_{\mathrm{visit}}\sum_{s\in\mathcal{S}}\mathbf{1}[c_s\neq 0]+2\lambda_{\mathrm{visit}}\sum_{s<t}\mathbf{1}[c_s=c_t\neq 0],
\end{equation}
where the ordering $s<t$ is fixed and counts each unordered position pair once. Define
\begin{equation}
Q_s^{\mathrm{visit}}(x_s)=-\lambda_{\mathrm{visit}}\mathbf{1}[c_s\neq 0],
\qquad
f_{st}^{\mathrm{dup}}(x_s,x_t)=\mathbf{1}[c_s=c_t\neq 0],
\qquad
A_{st}^{\mathrm{dup}}=2\lambda_{\mathrm{visit}}.
\end{equation}
Thus the global visit-count penalty is represented by a constant, unary terms, and pairwise predicates. The unary and pairwise terms must be retained together, because the duplicate predicate alone enforces at most one visit rather than exactly one visit. The constant may be omitted for minimization but must be restored when reporting the original objective value or a zero visit-penalty value.

\paragraph{Route contiguity and load consistency.}
Unused positions must form a suffix. For each $(s,t)\in\mathcal{B}$, define
\begin{equation}
f_{st}^{\mathrm{gap}}=\mathbf{1}[c_s=0]\,\mathbf{1}[c_t\neq 0].
\end{equation}
At the first position, for each vehicle $v$, define
\begin{equation}
g_v^{\mathrm{init}}(x_{v,1})=\mathbf{1}[c_{v,1}\neq 0]\,\mathbf{1}[b_{v,1}\neq q_{c_{v,1}}].
\end{equation}
For consecutive positions $s=(v,\ell)$, $t=(v,\ell+1)$ with $c_s\neq 0$ and $c_t\neq 0$, define
\begin{equation}
f_{st}^{\mathrm{load}}(x_s,x_t)=\mathbf{1}[c_s\neq 0]\,\mathbf{1}[c_t\neq 0]\,\mathbf{1}[b_t\neq b_s+q_{c_t}].
\end{equation}
Customer demands in these expressions are accessed only when the customer is nonzero. The corresponding coefficients $\lambda_{\mathrm{gap}},\lambda_{\mathrm{init}},\lambda_{\mathrm{load}}$ are positive. No separate predicate for $b_{v,\ell}>Q_v$ is needed, because such values are outside the domain.

\paragraph{Complete objective and feasibility.}
The CVRP predicate types retain the customer-pair indices in the travel terms:
\begin{equation}
\mathcal{P}_{\mathrm{CVRP}}=(\mathcal{C}\times\mathcal{C})\cup\{(\mathrm{ret},a):a\in\mathcal{C}\}\cup\{\mathrm{gap},\mathrm{load},\mathrm{dup}\}.
\end{equation}
Their supports are
\begin{align}
E^{(a,b)}&=\mathcal{B}\quad(\forall a,b\in\mathcal{C}), & E^{(\mathrm{ret},a)}&=\mathcal{B}\quad(\forall a\in\mathcal{C}),\\
E^{(\mathrm{gap})}&=E^{(\mathrm{load})}=\mathcal{B}, & E^{(\mathrm{dup})}&=\{(s,t):s,t\in\mathcal{S},\ s<t\}.
\end{align}
Here $p=(a,b)$ indexes the existing predicate $f_{st}^{(a,b)}$ with coefficient $d_{ab}$, and $p=(\mathrm{ret},a)$ indexes $f_{st}^{\mathrm{ret},a}$ with coefficient $d_{a0}$. Thus $|\mathcal{P}_{\mathrm{CVRP}}|=O(n_{\mathrm{cust}}^2)$ rather than a constant. Use lexicographic ordering of the position labels $(v,\ell)$, so every consecutive-position pair in $\mathcal{B}$ also satisfies $s<t$. The unary departure, terminal-return, visit, and initialization terms remain outside the supports. Terms with zero travel coefficients need not be stored or evaluated.

Combining the expanded terms gives the discrete quadratic objective
\begin{equation}
\begin{aligned}
H_{\mathrm{CVRP}}(\boldsymbol{x})={}&H_{\mathrm{travel}}(\boldsymbol{x})+\lambda_{\mathrm{visit}}n_{\mathrm{cust}}+\sum_{s\in\mathcal{S}}Q_s^{\mathrm{visit}}(x_s)+2\lambda_{\mathrm{visit}}\sum_{s<t}f_{st}^{\mathrm{dup}}(x_s,x_t)\\
&\lambda_{\mathrm{gap}}\sum_{(s,t)\in\mathcal{B}}f_{st}^{\mathrm{gap}}(x_s,x_t)+\lambda_{\mathrm{init}}\sum_v g_v^{\mathrm{init}}(x_{v,1})+\lambda_{\mathrm{load}}\sum_{(s,t)\in\mathcal{B}}f_{st}^{\mathrm{load}}(x_s,x_t).
\end{aligned}
\end{equation}
Every zero-penalty assignment visits each customer exactly once, has contiguous routes, and initializes and propagates cumulative demand consistently. Because loads are bounded by vehicle capacities, these routes are capacity-feasible, and their travel objective equals the total depot-to-depot route cost. Conversely, every feasible route set with at most $L$ customers per route has a zero-penalty encoding obtained by assigning its cumulative demands to the corresponding load-variable values. This establishes exact representation of the stated penalized objective. To guarantee that the stated conditions exist and that unconstrained global minimization returns a feasible assignment, the penalty weights must dominate the possible improvement in the travel objective; positive weights alone do not establish this guarantee. For example, when travel costs are nonnegative and every nonzero constraint penalty has magnitude at least a common weight, any such weight larger than the cost of a known feasible solution is sufficient.

\paragraph{Predicate-gated local evaluation.}
The objective difference is computed using the affected-term evaluation described in Section~\ref{sec:supp_local_eval}, with the problem-specific predicates and parameters defined above. A change at position $s$ affects its unary terms, consecutive-position terms incident to $s$, and duplicate-customer predicates connecting $s$ to other positions. For a change from customer $a$ to $b$, the visit-penalty difference is
\begin{equation}
\Delta_s(a;\boldsymbol{x})= H_{\mathrm{visit}}(\boldsymbol{x}_{[s\to a]})-H_{\mathrm{visit}}(\boldsymbol{x})=-\lambda_{\mathrm{visit}}\bigl(\mathbf{1}[a\neq 0]-\mathbf{1}[c_s\neq 0]\bigr)+2\lambda_{\mathrm{visit}}\sum_{t\neq s}\bigl(\mathbf{1}[a=c_t\neq 0]-\mathbf{1}[c_s=c_t\neq 0]\bigr).
\end{equation}
where the constant cancels. This difference is evaluated with the affected travel, gap, and load terms using the common local-evaluation procedure. Only the adjacent route terms are local in the route sequence; the duplicate term has all-position support and must not be described as requiring only predecessor and successor checks. Customer-count caches can accelerate this calculation but are optional runtime data and are not assumed in the representation-size analysis below.

\paragraph{Representation size.}
The representation-size comparison considers explicitly materialized pairwise interaction tables and the predicate-based description under the same customer--load state encoding.
Let $n_{\mathrm{slot}}=n_{\mathrm{veh}}L$ denote the total number of vehicle-position variables, and let $n_{\mathrm{adj}}=|\mathcal{B}|$ denote the number of consecutive-position pairs. For vehicle $v$, the number of possible values per position is
$k_v=1+n_{\mathrm{cust}}(Q_v+1)$.
The total number of possible values across all variables is
$N=L\sum_{v=1}^{n_{\mathrm{veh}}}k_v$. 

Under a uniform vehicle capacity $Q$, each position variable has $k=1+n_{\mathrm{cust}}(Q+1)$ possible values. Since the duplicate-visit interactions involve all unordered pairs of distinct positions, explicitly materializing the pairwise interaction tables requires
\begin{equation} 
    C_{\mathrm{exp}}^{\mathrm{CVRP}} = \Theta(n_{\mathrm{slot}}^2k^2) = \Theta\left( n_{\mathrm{slot}}^2 n_{\mathrm{cust}}^2 (Q+1)^2 \right). 
\end{equation}
For the direct binary-predicate decomposition, the representation stores the customer-pair-indexed transition predicates, their coefficients and supports, the duplicate-visit interactions, and the problem parameters. Its description size satisfies
\begin{equation} 
    C_{\mathcal{P}}^{\mathrm{CVRP}} = O\left( n_{\mathrm{adj}}n_{\mathrm{cust}}^2 + n_{\mathrm{slot}}^2 + n_{\mathrm{cust}}^2 + n_{\mathrm{cust}} + n_{\mathrm{veh}} \right). 
\end{equation}
The predicate-based representation therefore avoids explicitly expanding the pairwise interactions over all possible customer and cumulative-load values. This comparison concerns the stated customer--load encoding and does not imply a memory advantage over alternative CVRP formulations.

\subsubsection{0--1 Knapsack Problem}
\label{sec:supp_knapsack}

\paragraph{Problem and state representation.}
Consider a 0--1 knapsack problem with $n$ items
\cite{martello1990knapsack}. Item $i$ has value $v_i\geq 0$ and
integer weight $w_i>0$, and the knapsack has integer capacity $C$.
For each item $i$, define the decision variable
\begin{equation}
x_i=(y_i,z_i),
\end{equation}
where $y_i\in\{0,1\}$ indicates whether item $i$ is selected and
$z_i\in\{0,\ldots,C\}$ represents the cumulative weight of the
selected items among items $1,\ldots,i$. The domain restriction on
$z_i$ embeds the capacity bound in its domain.

\paragraph{Objective and predicates.}
The value-maximization objective is represented under the minimization
convention by the unary term
\begin{equation}
Q_i^{(\mathrm{value})}(x_i)
=
-v_i y_i.
\end{equation}
Because there is no preceding cumulative-weight variable $z_0$, the
initial condition is represented by the unary initialization term
\begin{equation}
Q_1^{(\mathrm{init})}(x_1)
=
\lambda_{\mathrm{load}}
\mathbf{1}[z_1\neq w_1y_1].
\end{equation}
For each $i=2,\ldots,n$, define the cumulative-weight transition
predicate
\begin{equation}
f_{i-1,i}^{(\mathrm{load})}(x_{i-1},x_i)
=
\mathbf{1}
\left[
z_i\neq z_{i-1}+w_i y_i
\right],
\end{equation}
with coefficient
\begin{equation}
A_{i-1,i}^{(\mathrm{load})}
=
\lambda_{\mathrm{load}}>0.
\end{equation}
The single pairwise predicate type has support
\begin{equation}
E^{(\mathrm{load})}=\{(i-1,i):i=2,\ldots,n\}.
\end{equation}
The initialization term is unary and is not a member of this support.
The resulting penalized objective is
\begin{equation}
H_{\mathrm{KP}}(\boldsymbol{x})
=
\sum_{i=1}^{n}
Q_i^{(\mathrm{value})}(x_i)
+
Q_1^{(\mathrm{init})}(x_1)
+
\lambda_{\mathrm{load}}
\sum_{i=2}^{n}
f_{i-1,i}^{(\mathrm{load})}(x_{i-1},x_i).
\label{eq:knapsack_predicate_objective}
\end{equation}

\paragraph{Exactness and feasibility.}
If the initialization term and all cumulative-weight transition
predicates vanish, induction on $i$ gives
\begin{equation}
z_i
=
\sum_{j=1}^{i}w_jy_j,
\qquad
i=1,\ldots,n.
\end{equation}
Because $z_i\in\{0,\ldots,C\}$, this identity implies
\begin{equation}
\sum_{i=1}^{n}w_i y_i
=
z_n
\leq C.
\end{equation}
Conversely, every feasible item selection determines a unique sequence
of cumulative weights within these domains and therefore yields zero
penalty. Hence the zero-penalty assignments correspond exactly to
feasible knapsack selections.

If selecting an item would increase the cumulative weight above $C$,
no value in the domain of $z_i$ can satisfy the corresponding
transition equation. At least one initialization or transition term
is therefore activated. A sufficient condition for every global
minimizer to be penalty-free is
\begin{equation}
\lambda_{\mathrm{load}}
>
\sum_{i=1}^{n}v_i.
\end{equation}
Under this condition, any assignment with at least one violated load
term has a larger objective value than the feasible empty selection.

\paragraph{Predicate-gated local evaluation.}
Changing $x_i=(y_i,z_i)$ affects its unary value term, the unary
initialization term when $i=1$, and at most two load-transition
predicates: the transitions from $i-1$ to $i$ and from $i$ to $i+1$.
The exact objective difference can therefore be evaluated from a
constant number of affected terms for a specified candidate value.

\paragraph{Representation size.}
Each item variable has $2(C+1)$ possible values. Explicitly materializing the
pairwise interaction table for each of the $n-1$ load transitions
requires
\begin{equation}
C_{\mathrm{exp}}^{\mathrm{KP}}
=
\Theta(nC^2)
\end{equation}
entries. The predicate-based representation stores the item values
and weights, one unary initialization term, and $n-1$ load-transition
terms, giving
\begin{equation}
C_{\mathcal{P}}^{\mathrm{KP}}
=
\Theta(n).
\end{equation}
The predicate-based representation therefore avoids the quadratic
expansion over cumulative-weight values. The variable domains nevertheless
have size $\Theta(C)$, so this construction is pseudopolynomial in the
numerical capacity $C$ rather than polynomial in the bit length of
$C$.

\subsubsection{Facility Location Problems}
\label{sec:supp_facility_location}

Facility location models jointly determine which facilities to open
and how clients are assigned to the opened facilities
\cite{cornuejols1990ufl,daskin1995network}.

\paragraph{Uncapacitated facility location.}
Let $\mathcal{C}$ and $\mathcal{F}$ denote the sets of clients and
candidate facilities, respectively. Opening facility $j\in\mathcal{F}$
incurs cost $F_j\geq 0$, and assigning client $i\in\mathcal{C}$ to
facility $j$ incurs cost $c_{ij}\geq 0$. Define the client-assignment
variable
\begin{equation}
x_i\in\mathcal{F}
\end{equation}
and the facility-opening variable
\begin{equation}
y_j\in\{0,1\}.
\end{equation}
The unary contributions are
\begin{equation}
Q_i^{(\mathrm{assign})}(x_i)
=
c_{i,x_i},
\qquad
Q_j^{(\mathrm{open})}(y_j)
=
F_jy_j.
\end{equation}
For each client--facility pair $(i,j)$, define the closed-facility
predicate
\begin{equation}
f_{ij}^{(\mathrm{closed})}(x_i,y_j)
=
\mathbf{1}[x_i=j]\mathbf{1}[y_j=0],
\end{equation}
with coefficient
\begin{equation}
A_{ij}^{(\mathrm{closed})}
=
\lambda_{\mathrm{open}}>0.
\end{equation}
Using the distinct client-variable and facility-variable labels as endpoints, the support is
\begin{equation}
E^{(\mathrm{closed})}=\{(x_i,y_j):i\in\mathcal{C},\ j\in\mathcal{F}\}.
\end{equation}
The notation $f_{ij}^{(\mathrm{closed})}$ abbreviates the predicate on the ordered variable-label pair $(x_i,y_j)$; the first argument is a client assignment and the second is a facility-opening value.
The penalized objective is
\begin{equation}
\begin{aligned}
H_{\mathrm{UFL}}(\boldsymbol{x},\boldsymbol{y})
&=
\sum_{i\in\mathcal{C}}
c_{i,x_i}
+
\sum_{j\in\mathcal{F}}
F_jy_j
\\
&\quad+
\lambda_{\mathrm{open}}
\sum_{i\in\mathcal{C}}
\sum_{j\in\mathcal{F}}
f_{ij}^{(\mathrm{closed})}(x_i,y_j).
\end{aligned}
\label{eq:ufl_predicate_objective}
\end{equation}
Because each client variable directly selects one facility, no
additional one-hot assignment constraint is required. A zero-penalty
assignment allocates every client to an open facility. A sufficient
condition for every global minimizer to be penalty-free is
\begin{equation}
\lambda_{\mathrm{open}}
>
\sum_{j\in\mathcal{F}}F_j
+
\sum_{i\in\mathcal{C}}
\max_{j\in\mathcal{F}}c_{ij}.
\end{equation}
This conservative bound exceeds the full range of the nonpenalty
terms over the finite variable domains.

Changing a client assignment $x_i$ affects its unary assignment cost
and the closed-facility predicates connecting client $i$ to candidate
facilities. Changing $y_j$ affects its unary opening cost and the
closed-facility predicates connecting facility $j$ to all clients.

\paragraph{Capacitated facility location.}
Suppose that client $i$ has integer demand $d_i>0$ and facility $j$
has integer capacity $C_j>0$. The capacity constraint
\begin{equation}
\sum_{i\in\mathcal{C}}
d_i\mathbf{1}[x_i=j]
\leq C_j
\end{equation}
is not pairwise in the client-assignment variables. It can be
localized by introducing facility-specific cumulative-demand variables.
Fix an ordering $1,\ldots,n_{\mathrm{cli}}$ of the clients, where
$n_{\mathrm{cli}}=|\mathcal{C}|$. For every facility $j$ and client
index $i$, define the auxiliary variable
\begin{equation}
s_{ji}=(a_{ji},z_{ji}),
\end{equation}
where
\begin{equation}
a_{ji}\in\{0,1\},
\qquad
z_{ji}\in\{0,\ldots,C_j\}.
\end{equation}
Here, $a_{ji}$ indicates whether client $i$ is assigned to facility
$j$, and $z_{ji}$ is the cumulative demand assigned to facility $j$
through client $i$.

Assignment consistency is enforced by
\begin{equation}
f_{i,ji}^{(\mathrm{assign})}(x_i,s_{ji})
=
\mathbf{1}
\left[
a_{ji}\neq\mathbf{1}[x_i=j]
\right].
\end{equation}
Because no preceding cumulative-demand variable is defined for the
first client, define the unary initialization term
\begin{equation}
Q_{j1}^{(\mathrm{init})}(s_{j1})
=
\lambda_{\mathrm{load}}
\mathbf{1}[z_{j1}\neq d_1a_{j1}].
\end{equation}
For each $i=2,\ldots,n_{\mathrm{cli}}$, define the load-transition
predicate
\begin{equation}
f_{j,i-1,i}^{(\mathrm{load})}(s_{j,i-1},s_{ji})
=
\mathbf{1}
\left[
z_{ji}\neq z_{j,i-1}+d_i a_{ji}
\right].
\end{equation}
Consistency with the facility-opening variable is enforced by
\begin{equation}
f_{j,ji}^{(\mathrm{open})}(y_j,s_{ji})
=
\mathbf{1}[a_{ji}=1]\mathbf{1}[y_j=0].
\end{equation}
Assign the coefficients
\begin{equation}
A_{i,ji}^{(\mathrm{assign})}
=
\lambda_{\mathrm{assign}},
\qquad
A_{j,i-1,i}^{(\mathrm{load})}
=
\lambda_{\mathrm{load}},
\qquad
A_{j,ji}^{(\mathrm{open})}
=
\lambda_{\mathrm{open}},
\end{equation}
where all three penalty coefficients are positive. 
The resulting objective is
\begin{equation}
\begin{aligned}
H_{\mathrm{CFL}}(\boldsymbol{x},\boldsymbol{y},\boldsymbol{s})
&=
\sum_{i\in\mathcal{C}}c_{i,x_i}
+
\sum_{j\in\mathcal{F}}F_jy_j
\\
&\quad+
\lambda_{\mathrm{assign}}
\sum_{i\in\mathcal{C}}
\sum_{j\in\mathcal{F}}
f_{i,ji}^{(\mathrm{assign})}(x_i,s_{ji})
\\
&\quad+
\sum_{j\in\mathcal{F}}
Q_{j1}^{(\mathrm{init})}(s_{j1})
\\
&\quad+
\lambda_{\mathrm{load}}
\sum_{j\in\mathcal{F}}
\sum_{i=2}^{n_{\mathrm{cli}}}
f_{j,i-1,i}^{(\mathrm{load})}(s_{j,i-1},s_{ji})
\\
&\quad+
\lambda_{\mathrm{open}}
\sum_{j\in\mathcal{F}}
\sum_{i\in\mathcal{C}}
f_{j,ji}^{(\mathrm{open})}(y_j,s_{ji}).
\end{aligned}
\label{eq:cfl_predicate_objective}
\end{equation}

\paragraph{Exactness and feasibility.}
If all penalty terms vanish, assignment consistency gives
$a_{ji}=\mathbf{1}[x_i=j]$. Induction along the load-transition chain
then gives
\begin{equation}
z_{ji}
=
\sum_{h=1}^{i}d_h\mathbf{1}[x_h=j].
\end{equation}
Because $z_{ji}\in\{0,\ldots,C_j\}$, the final cumulative demand
satisfies
\begin{equation}
\sum_{i\in\mathcal{C}}d_i\mathbf{1}[x_i=j]
=
z_{j,n_{\mathrm{cli}}}
\leq C_j
\end{equation}
for every facility $j$. The opening predicates additionally ensure
that every assigned facility is open. Conversely, every feasible
capacitated facility-location solution determines auxiliary-variable values
that make all penalty terms vanish.

\paragraph{Representation size.}
Let $n_{\mathrm{cli}}=|\mathcal{C}|$ and $n_{\mathrm{fac}}=|\mathcal{F}|$. The representation-size comparison considers explicitly materialized pairwise interaction tables and the predicate-based description under the same state encoding.
For uncapacitated facility location, each client-assignment variable has $n_{\mathrm{fac}}$ possible values, whereas each facility-opening variable has two possible values. Explicitly materializing the client--facility interaction tables requires
\begin{equation} 
    C_{\mathrm{exp}}^{\mathrm{UFL}} = \Theta(n_{\mathrm{cli}}n_{\mathrm{fac}}^2) 
\end{equation}
entries. The predicate-based representation stores the client--facility supports, assignment costs, opening costs, and a reusable closed-facility predicate, giving
\begin{equation} 
    C_{\mathcal{P}}^{\mathrm{UFL}} = \Theta(n_{\mathrm{cli}}n_{\mathrm{fac}}). 
\end{equation}

For capacitated facility location, the construction additionally introduces $n_{\mathrm{cli}}n_{\mathrm{fac}}$ auxiliary variables $s_{ji}=(a_{ji},z_{ji})$, each with $2(C_j+1)$ possible values. Let $Q_{\max}=\max_{j\in\mathcal{F}}C_j$. The explicitly materialized pairwise interaction tables require
\begin{equation} 
    C_{\mathrm{exp}}^{\mathrm{CFL}} = O\left( n_{\mathrm{cli}}n_{\mathrm{fac}}Q_{\max} (n_{\mathrm{fac}}+Q_{\max}) \right). 
\end{equation}
The predicate-based representation stores the corresponding supports, coefficients, assignment costs, opening costs, and facility-specific demand and capacity parameters. Its description size is
\begin{equation} 
    C_{\mathcal{P}}^{\mathrm{CFL}} = \Theta(n_{\mathrm{cli}}n_{\mathrm{fac}}). 
\end{equation}

These comparisons show that predicate-based representation avoids explicit expansion over assignment and cumulative-demand values. However, the CFL construction introduces auxiliary variables whose domains depend on the numerical facility capacities. It is therefore pseudopolynomial in those capacities, and the comparison does not imply a memory advantage over alternative facility-location encodings.

\subsubsection{Minimum-Weight Perfect Matching}
\label{sec:supp_mwpm}

\paragraph{Problem and state representation.}
Let $G=(V,E)$ be an undirected graph with edge weights
$w_{ij}=w_{ji}$ for $\{i,j\}\in E$. The minimum-weight perfect
matching problem seeks a subset of edges of minimum total weight such
that every vertex is incident to exactly one selected edge
\cite{kolmogorov2009blossom}. Assume that $G$ admits at least one
perfect matching.

For each vertex $i\in V$, define its neighbor set
\begin{equation}
\mathcal{N}_i
:=
\left\{
j\in V:
\{i,j\}\in E
\right\},
\end{equation}
and introduce the decision variable
\begin{equation}
x_i\in\mathcal{N}_i.
\end{equation}
The value $x_i=j$ means that vertex $i$ selects vertex $j$ as its
matching partner. Because each variable selects exactly one neighbor,
the remaining feasibility condition is that all partner selections are
mutual.

\paragraph{Objective and predicate.}
The contribution of vertex $i$ is represented by the unary term
\begin{equation}
Q_i(x_i)
:=
\frac{1}{2}w_{i,x_i}.
\end{equation}
Define the canonical edge support
\begin{equation}
E^{(\mathrm{cons})}
:=
\left\{
(i,j):
\{i,j\}\in E,\ i<j
\right\}.
\end{equation}
For each $(i,j)\in E^{(\mathrm{cons})}$, define the mutual-selection
consistency predicate
\begin{equation}
f_{ij}^{(\mathrm{cons})}(x_i,x_j)
:=
\mathbf{1}
\left[
\mathbf{1}[x_i=j]
\neq
\mathbf{1}[x_j=i]
\right],
\end{equation}
with coefficient
\begin{equation}
A_{ij}^{(\mathrm{cons})}
=
\lambda_{\mathrm{cons}}>0.
\end{equation}
The resulting penalized objective is
\begin{equation}
H_{\mathrm{MWPM}}(\boldsymbol{x})
=
\frac{1}{2}
\sum_{i\in V}
w_{i,x_i}
+
\lambda_{\mathrm{cons}}
\sum_{(i,j)\in E^{(\mathrm{cons})}}
f_{ij}^{(\mathrm{cons})}(x_i,x_j).
\label{eq:mwpm_predicate_objective}
\end{equation}

\paragraph{Exactness and feasibility.}
If all consistency predicates vanish, then
\begin{equation}
x_i=j
\quad\Longleftrightarrow\quad
x_j=i
\end{equation}
for every edge $\{i,j\}\in E$. Since every vertex selects exactly one
neighbor, the mutually selected edges form a perfect matching.
Conversely, every perfect matching defines a zero-penalty assignment by
setting $x_i=j$ and $x_j=i$ for every selected edge $\{i,j\}$.

For a zero-penalty assignment, each selected edge $\{i,j\}$ contributes
\begin{equation}
Q_i(j)+Q_j(i)
=
\frac{1}{2}w_{ij}
+
\frac{1}{2}w_{ji}
=
w_{ij},
\end{equation}
so the unary terms reproduce the total matching weight exactly. Thus,
minimizing Eq.~\eqref{eq:mwpm_predicate_objective} over zero-penalty
assignments is equivalent to the minimum-weight perfect matching
problem.

Let
\begin{equation}
R_Q
:=
\max_{\boldsymbol{x}}
\sum_{i\in V}Q_i(x_i)
-
\min_{\boldsymbol{x}}
\sum_{i\in V}Q_i(x_i)
\end{equation}
denote the range of the unary objective over the finite variable domains.
A sufficient condition for every global minimizer to be penalty-free is
\begin{equation}
\lambda_{\mathrm{cons}}>R_Q.
\end{equation}

\paragraph{Predicate-gated local evaluation.}
Changing the partner selected by vertex $i$ affects only its unary term
and the consistency predicates associated with edges incident to $i$.
For a specified candidate partner, the exact objective difference can
therefore be evaluated from the incident predicate terms without
materializing pairwise interaction tables.

\paragraph{Representation size.}
Let $k_i=|\mathcal{N}_i|$. Explicitly materializing the pairwise table
for every supported edge requires
\begin{equation}
C_{\mathrm{exp}}^{\mathrm{MWPM}}
=
\sum_{(i,j)\in E^{(\mathrm{cons})}}
k_i k_j
\end{equation}
entries. The predicate-based representation stores the graph support,
edge weights, neighbor sets, and a reusable consistency rule, giving
\begin{equation}
C_{\mathcal{P}}^{\mathrm{MWPM}}
=
O(|V|+|E|).
\end{equation}
For a dense graph, $k_i=\Theta(n)$ and $|E|=\Theta(n^2)$, where
$n=|V|$. Hence,
\begin{equation}
C_{\mathrm{exp}}^{\mathrm{MWPM}}
=
\Theta(n^4)
=
\Theta(N^2),
\qquad
C_{\mathcal{P}}^{\mathrm{MWPM}}
=
\Theta(n^2)
=
\Theta(N),
\end{equation}
where $N=\sum_{i\in V}k_i=\Theta(n^2)$.

Related partner-selection formulations can also be developed for
maximum matching \cite{edmonds1965paths}, bipartite maximum matching
\cite{hopcroft1973algorithm}, the assignment problem
\cite{kuhn1955hungarian}, and stable matching
\cite{gale1962college}.

\subsubsection{Subgraph isomorphism.}
Let $G_P=(V_P,E_P)$ be an undirected pattern graph and
$G_T=(V_T,E_T)$ an undirected target graph. The problem is to
determine whether an injective mapping from $V_P$ to $V_T$ exists
that preserves every pattern edge \cite{ullmann1976subgraph}.
Assume $n_P=|V_P|\leq n_T=|V_T|$. For each pattern vertex
$i\in V_P$, define a decision variable $x_i\in V_T$ representing
its image in the target graph. We minimize violations of injectivity
and edge preservation; an objective value of zero corresponds to a
valid non-induced subgraph embedding.

\paragraph{Objective and predicates.}
Using fixed orderings of the pattern vertices, define
\begin{align}
E^{(\mathrm{same})}
&:=\{(i,j):i,j\in V_P,\ i<j\},\\
E^{(\mathrm{nonedge})}
&:=\{(i,j):\{i,j\}\in E_P,\ i<j\}.
\end{align}
The predicates are
\begin{align}
f_{ij}^{(\mathrm{same})}(x_i,x_j)
&:=\mathbf{1}[x_i=x_j],\\
f_{ij}^{(\mathrm{nonedge})}(x_i,x_j)
&:=\mathbf{1}[\{x_i,x_j\}\notin E_T].
\end{align}
Assign positive coefficients $\lambda_{\mathrm{same}}$ and
$\lambda_{\mathrm{edge}}$ to these terms. The resulting objective is
\begin{equation}
\begin{aligned}
H_{\mathrm{SI}}(\boldsymbol{x})
&=\lambda_{\mathrm{same}}
\sum_{(i,j)\in E^{(\mathrm{same})}}
f_{ij}^{(\mathrm{same})}(x_i,x_j)\\
&\quad+\lambda_{\mathrm{edge}}
\sum_{(i,j)\in E^{(\mathrm{nonedge})}}
f_{ij}^{(\mathrm{nonedge})}(x_i,x_j).
\end{aligned}
\label{eq:subgraph_isomorphism_predicate}
\end{equation}

\paragraph{Exactness and feasibility.}
If all equality predicates vanish, distinct pattern vertices have
distinct images. If all nonedge predicates vanish, each pattern edge
maps to an edge in the target graph. Hence a zero-penalty assignment
is an injective edge-preserving embedding. Conversely, every such
embedding makes all predicate terms vanish. Since the coefficients
are positive and there are no negative objective terms, the minimum
objective value is zero if and only if the requested embedding exists.
This formulation addresses non-induced subgraph isomorphism; induced
subgraph isomorphism additionally requires nonedges of the pattern to
map to nonedges of the target.

\paragraph{Predicate-gated local evaluation.}
Changing $x_i$ affects only the equality predicates involving
pattern vertex $i$ and the nonedge predicates associated with pattern
edges incident to $i$. The objective difference can be evaluated
from these terms using a shared target-graph adjacency representation.

\paragraph{Representation size.}
Each variable has $n_T$ possible values, giving $N=n_Pn_T$, the total number of possible values across all variables. For $n_P\geq2$,
explicitly materializing all supported pairwise tables requires
\begin{equation}
C_{\mathrm{exp}}^{\mathrm{SI}}
=\Theta(n_P^2n_T^2)=\Theta(N^2).
\end{equation}
The predicate representation stores $O(n_P^2)$ pattern-pair support
entries, the target graph once as a shared adjacency matrix of
$O(n_T^2)$ entries, and reusable predicate rules. Therefore,
\begin{equation}
C_{\mathcal{P}}^{\mathrm{SI}}=O(n_P^2+n_T^2).
\end{equation}
This count includes the shared target-graph data and does not imply
a reduction in the size of the target input itself.

\subsubsection{Maximum-weight clique.}
Let $G=(V,E)$ be an undirected graph with nonnegative vertex weights
$v_a$, and let $n=|V|$. The objective is to select a subset of
mutually adjacent vertices that maximizes their total weight
\cite{jiang2017weightclique}. For each selection position
$r=1,\ldots,n$, define a decision variable
\begin{equation}
x_r\in V\cup\{\bot\},
\end{equation}
where $x_r=a$ indicates that vertex $a$ is selected and $x_r=\bot$
denotes an unused position. The number of selected vertices is
therefore determined by the assignment rather than specified in
advance.

\paragraph{Objective and predicates.}
The vertex-weight objective is represented under the minimization
convention by the unary contribution
\begin{equation}
Q_r(x_r)
:=
\begin{cases}
-v_{x_r}, & x_r\neq\bot,\\
0, & x_r=\bot.
\end{cases}
\end{equation}
For each pair of selection positions $r<s$, define
\begin{equation}
f_{rs}^{(\mathrm{invalid})}(x_r,x_s)
:=\mathbf{1}\bigl[x_r\neq\bot,\ x_s\neq\bot, \bigl(x_r=x_s\ \mathrm{or}\ \{x_r,x_s\}\notin E\bigr)\bigr].
\end{equation}
The corresponding support and coefficient are
\begin{equation}
E^{(\mathrm{invalid})}
:=\{(r,s):1\leq r<s\leq n\},
\qquad
A_{rs}^{(\mathrm{invalid})}=\lambda_{\mathrm{clique}}>0.
\end{equation}
The resulting penalized objective is
\begin{equation}
H_{\mathrm{MWC}}(\boldsymbol{x})
=\sum_{r=1}^{n}Q_r(x_r)
+\lambda_{\mathrm{clique}}
\sum_{(r,s)\in E^{(\mathrm{invalid})}}
f_{rs}^{(\mathrm{invalid})}(x_r,x_s).
\label{eq:weighted_clique_predicate}
\end{equation}

\paragraph{Exactness and feasibility.}
If all invalid-pair predicates vanish, the selected vertices are
distinct and mutually adjacent, and hence form a clique. Conversely,
any clique can be represented by placing its vertices in distinct
selection positions and assigning $\bot$ to the remaining positions.
For a zero-penalty assignment, the objective equals the negative sum
of the selected vertex weights. Thus, minimizing the objective over
zero-penalty assignments is equivalent to maximizing the clique
weight.

A sufficient condition for every global minimizer to be penalty-free
is
\begin{equation}
\lambda_{\mathrm{clique}}
>
n\max_{a\in V}v_a.
\end{equation}
Indeed, an assignment with at least one violated predicate has
objective value greater than zero under this condition, whereas the
empty selection is feasible and has objective value zero. The number
of selected vertices is determined implicitly by
\begin{equation}
k(\boldsymbol{x})
=\sum_{r=1}^{n}\mathbf{1}[x_r\neq\bot].
\end{equation}
Different permutations of the selected vertices among the selection
positions represent the same clique. This symmetry does not affect
exactness but may affect search efficiency.

\paragraph{Predicate-gated local evaluation.}
Changing the value assigned to selection position $r$ affects only its unary
contribution and the invalid-pair predicates involving $r$. The
objective difference can therefore be evaluated from these incident
terms without materializing the expanded pairwise interaction tables.

\paragraph{Representation size.}
Each selection variable has $n+1$ possible values, giving
$N=n(n+1)=\Theta(n^2)$, the total number of possible values across all variables. Explicit pairwise interaction tables for all
selection-position pairs require
\begin{equation}
C_{\mathrm{exp}}^{\mathrm{MWC}}
=\Theta(n^4)
=\Theta(N^2).
\end{equation}
The predicate-based representation stores the $\Theta(n^2)$
position-pair support, a shared graph adjacency representation of at
most $O(n^2)$ elements, the vertex weights, and a reusable predicate
rule. Consequently,
\begin{equation}
C_{\mathcal{P}}^{\mathrm{MWC}}
=\Theta(n^2)
=\Theta(N).
\end{equation}
These counts characterize the stated selection-position encoding and
do not imply an improvement in search complexity.

\subsubsection{Minimum linear arrangement.}
Let $G=(V,E)$ be an undirected graph with $n=|V|$ and nonnegative
edge weights $w_{ij}$. The objective is to assign the vertices to
distinct positions on a line so as to minimize the total weighted
length of the edges \cite{diaz1998minla}. For each vertex $i\in V$,
define a decision variable $x_i\in\mathbb{Z}_n$ representing its
position. The original constrained objective is
\begin{equation}
\min_{\boldsymbol{x}}
\sum_{\{i,j\}\in E}w_{ij}|x_i-x_j|. 
\qquad \text{subject to}\quad x_i\neq x_j,\qquad \forall i<j.
\end{equation}
In the predicate-based formulation, the distinct-position constraint
is enforced by a penalty, while each distance is decomposed into
binary threshold predicates.

\paragraph{Objective and predicates.}
For each $\ell\in\{1,\ldots,n-1\}$, define the threshold predicate
\begin{equation}
f_{ij}^{(\mathrm{dist},\ell)}(x_i,x_j)
:=\mathbf{1}[|x_i-x_j|\geq\ell]
\end{equation}
with coefficient $A_{ij}^{(\mathrm{dist},\ell)}=w_{ij}$ and support
\begin{equation}
E^{(\mathrm{dist},\ell)}
:=\{(i,j):\{i,j\}\in E,\ i<j\}.
\end{equation}
To prevent two vertices from occupying the same position, define
\begin{equation}
f_{ij}^{(\mathrm{same})}(x_i,x_j):=\mathbf{1}[x_i=x_j],
\qquad
E^{(\mathrm{same})}:=\{(i,j):1\leq i<j\leq n\},
\end{equation}
with coefficient $A_{ij}^{(\mathrm{same})}=\lambda_{\mathrm{same}}>0$.
The resulting penalized objective is
\begin{equation}
\begin{aligned}
H_{\mathrm{MinLA}}(\boldsymbol{x})
&=\sum_{\ell=1}^{n-1}
\sum_{(i,j)\in E^{(\mathrm{dist},\ell)}}
w_{ij}f_{ij}^{(\mathrm{dist},\ell)}(x_i,x_j)\\
&\quad+\lambda_{\mathrm{same}}
\sum_{(i,j)\in E^{(\mathrm{same})}}
f_{ij}^{(\mathrm{same})}(x_i,x_j).
\end{aligned}
\label{eq:minla_predicate_objective}
\end{equation}

\paragraph{Exactness and feasibility.}
For all $a,b\in\mathbb{Z}_n$, the identity
\begin{equation}
|a-b|=\sum_{\ell=1}^{n-1}\mathbf{1}[|a-b|\geq\ell]
\end{equation}
shows that the threshold terms reproduce every weighted edge length
exactly. If all same-position predicates vanish, the $n$ positions
are distinct and therefore form a permutation of $\mathbb{Z}_n$.
Conversely, every valid linear arrangement incurs zero same-position
penalty. Choosing $\lambda_{\mathrm{same}}$ greater than the full
range of the nonpenalty objective over the finite variable domains is a
sufficient condition for every global minimizer to be a permutation.
The penalized minimum then equals the original minimum arrangement cost.

\paragraph{Predicate-gated local evaluation.}
Changing the position $x_i$ affects only the distance predicates
associated with graph edges incident to vertex $i$ and the
same-position predicates involving $i$. Their exact differences can
be evaluated without materializing pairwise interaction tables.
Evaluating all threshold predicates separately may nevertheless be
more expensive than computing $|x_i-x_j|$ directly.

\paragraph{Representation size.}
Each variable has $n$ possible values, giving $N=n^2$ possible values across all variables. For a dense graph,
explicitly materializing the pairwise tables requires
\begin{equation}
C_{\mathrm{exp}}^{\mathrm{MinLA}}
=\Theta(n^4)=\Theta(N^2).
\end{equation}
Counting each threshold predicate term separately gives
\begin{equation}
C_{\mathcal{P}}^{\mathrm{MinLA}}
=O(n|E|+n^2),
\end{equation}
which is $O(n^3)$ in the dense case. Reusable supports and shared
edge-weight data may reduce the stored description, but this bound
conservatively counts threshold terms individually. The size bound
does not establish an improvement in local-evaluation time.

\subsubsection{3-Satisfiability}
\label{sec:supp_3sat_domain_lifting}

The 3-satisfiability problem consists of Boolean variables
$x_i\in\{0,1\}$ and clauses containing three literals
\cite{garey1979computers}. A three-literal clause is a genuinely
higher-order interaction and is not represented directly by the
unary--pairwise formulation over the original Boolean variables.
It can nevertheless be represented exactly by introducing one
auxiliary variable with domain $\mathbb{Z}_8$ for each clause.

\paragraph{Auxiliary clause variable.}
Let $c=1,\ldots,m$ index the clauses, and let
$i_{c1}$, $i_{c2}$, and $i_{c3}$ denote the indices of the Boolean
variables appearing in clause $c$. Introduce
\begin{equation}
s_c\in\mathbb{Z}_8.
\end{equation}
The value $s_c$ encodes the three local Boolean values associated with
clause $c$. Define the bit-extraction function
\begin{equation}
\operatorname{bit}_{\ell}(s)
:=
\left\lfloor
\frac{s}{2^{\ell-1}}
\right\rfloor
\bmod 2,
\qquad
\ell\in\{1,2,3\}.
\end{equation}
Equivalently,
\begin{equation}
s_c
=
\operatorname{bit}_{1}(s_c)
+
2\operatorname{bit}_{2}(s_c)
+
4\operatorname{bit}_{3}(s_c).
\end{equation}
The extracted bits are functions of $s_c$, not additional decision
variables.

Let $\sigma_{c\ell}\in\{0,1\}$ indicate whether literal $\ell$ of
clause $c$ is negated, and define the corresponding literal value by
\begin{equation}
L_{c\ell}(s_c)
:=
\begin{cases}
\operatorname{bit}_{\ell}(s_c),
& \sigma_{c\ell}=0,\\
1-\operatorname{bit}_{\ell}(s_c),
& \sigma_{c\ell}=1.
\end{cases}
\end{equation}

\paragraph{Clause and consistency terms.}
A clause is violated only when all three of its literals are false.
This condition is represented by the unary term
\begin{equation}
Q_c^{(\mathrm{viol})}(s_c)
=
\lambda_{\mathrm{sat}}
\mathbf{1}
\left[
L_{c1}(s_c)=0,\,
L_{c2}(s_c)=0,\,
L_{c3}(s_c)=0
\right].
\end{equation}
For each literal position $\ell\in\{1,2,3\}$, define the pairwise
consistency type $p=(\mathrm{cons},\ell)$ with ordered support
\begin{equation}
E^{(\mathrm{cons},\ell)}=\{(s_c,x_{i_{c\ell}}):c=1,\ldots,m\}.
\end{equation}
The clause-variable labels and original Boolean-variable labels are distinct. We retain $f_{c\ell}^{(\mathrm{cons})}$ as shorthand for the predicate of type $(\mathrm{cons},\ell)$ on the ordered pair $(s_c,x_{i_{c\ell}})$. Its definition is
\begin{equation}
f_{c\ell}^{(\mathrm{cons})}
\left(
s_c,x_{i_{c\ell}}
\right)
=
\mathbf{1}
\left[
\operatorname{bit}_{\ell}(s_c)
\neq
x_{i_{c\ell}}
\right],
\end{equation}
with coefficient
\begin{equation}
A_{c\ell}^{(\mathrm{cons})}
=
\lambda_{\mathrm{cons}}>0.
\end{equation}
The coefficient shorthand uses the same pair and type. Including $\ell$ in the predicate type distinguishes different literal occurrences even when a clause repeats a Boolean variable. Clause-violation terms are unary and do not belong to these supports.
The resulting penalized objective is
\begin{equation}
\begin{aligned}
H_{\mathrm{3SAT}}(\boldsymbol{x},\boldsymbol{s})
&=
\sum_{c=1}^{m}
Q_c^{(\mathrm{viol})}(s_c)
\\
&\quad+
\lambda_{\mathrm{cons}}
\sum_{c=1}^{m}
\sum_{\ell=1}^{3}
f_{c\ell}^{(\mathrm{cons})}
\left(
s_c,x_{i_{c\ell}}
\right).
\end{aligned}
\label{eq:3sat_domain_lifting_objective}
\end{equation}
The decision variables are the $n$ Boolean variables $x_i\in\{0,1\}$
and the $m$ auxiliary clause variables $s_c\in\mathbb{Z}_8$.

\paragraph{Exactness.}
If every consistency predicate vanishes, then
\begin{equation}
\operatorname{bit}_{\ell}(s_c)
=
x_{i_{c\ell}}
\end{equation}
for every clause $c$ and literal position $\ell$. Consequently,
$Q_c^{(\mathrm{viol})}(s_c)$ is positive if and only if clause $c$
is violated by the Boolean assignment $\boldsymbol{x}$. Therefore,
\begin{equation}
H_{\mathrm{3SAT}}(\boldsymbol{x},\boldsymbol{s})=0
\end{equation}
if and only if $\boldsymbol{x}$ satisfies all clauses and the auxiliary
auxiliary-variable values are consistent with $\boldsymbol{x}$.

For satisfiability as a zero-objective decision problem, any positive
values of $\lambda_{\mathrm{sat}}$ and
$\lambda_{\mathrm{cons}}$ preserve this equivalence. For an
optimization variant that minimizes the number or total weight of
violated clauses, $\lambda_{\mathrm{cons}}$ must exceed the maximum
possible improvement in the clause-violation terms obtainable by an
inconsistent auxiliary-variable value.

\paragraph{Interpretation and limitation.}
This construction introduces one auxiliary variable with eight possible values,
three pairwise consistency predicates, and one unary violation term
per clause. Its size is linear in the number of clauses:
\begin{equation}
n_{\mathrm{aux}}=m,
\qquad
C_{\mathcal{P}}^{\mathrm{3SAT}}=\Theta(m).
\end{equation}
The construction is exact, but it does not expose a compact pairwise
structure inherent to 3-SAT. Instead, it lifts each three-variable
local configuration into a domain with eight possible values and then enforces
consistency through pairwise predicates. It therefore demonstrates
representability through domain lifting rather than compression of a
higher-order interaction.

\subsubsection{Problems Based on Equality Interactions}
\label{sec:supp_same_state_problems}

Several discrete optimization problems can be represented using the
equality predicate
\begin{equation}
f_{ij}^{(\mathrm{same})}(x_i,x_j)
:=
\mathbf{1}[x_i=x_j].
\label{eq:same_state_predicate}
\end{equation}
The following examples use the same equality rule but differ in the
interpretation of the variable values and coefficients.
For an undirected graph, each edge is assigned a fixed canonical orientation and stored once. Graph coloring and Max-$k$-Cut use $E^{(\mathrm{same})}=E$ in that orientation. Correlation clustering uses $E^{(\mathrm{same})}=E^+\cup E^-$, with the sign of the coefficient encoding the edge preference. Zero-weight edges may be omitted.

\paragraph{Graph coloring.}
Let $G=(V,E)$ be an undirected graph, and let
$x_i\in\mathbb{Z}_k$ denote the color assigned to vertex $i\in V$
\cite{garey1979computers}. A monochromatic edge is penalized by
assigning
\begin{equation}
A_{ij}^{(\mathrm{same})}
=
\lambda_{ij}>0,
\qquad
(i,j)\in E.
\end{equation}
The resulting objective is
\begin{equation}
H_{\mathrm{color}}(\boldsymbol{x})
=
\sum_{(i,j)\in E}
\lambda_{ij}
f_{ij}^{(\mathrm{same})}(x_i,x_j).
\label{eq:graph_coloring_predicate}
\end{equation}
A zero-valued assignment is a proper $k$-coloring. In the unweighted
case, the coefficients can be set to a common positive value
$\lambda_{ij}=\lambda$.

\paragraph{Weighted Max-$k$-Cut.}
Let $G=(V,E)$ be an undirected graph with nonnegative edge weights
$w_{ij}$, and let $x_i\in\mathbb{Z}_k$ identify the partition
containing vertex $i$ \cite{frieze1997maxkcut}. Maximizing the total
weight of edges whose endpoints belong to different partitions is
equivalent, up to the constant $\sum_{(i,j)\in E}w_{ij}$, to
minimizing
\begin{equation}
H_{\mathrm{cut}}(\boldsymbol{x})
=
\sum_{(i,j)\in E}
w_{ij}
f_{ij}^{(\mathrm{same})}(x_i,x_j).
\label{eq:max_k_cut_predicate}
\end{equation}
Thus,
\begin{equation}
A_{ij}^{(\mathrm{same})}
=
w_{ij}.
\end{equation}
The conventional weighted Max-Cut problem is recovered when $k=2$.

\paragraph{Correlation clustering.}
Let $G=(V,E^{+}\cup E^{-})$ be a signed graph, where an edge in
$E^{+}$ favors assigning its endpoints to the same cluster and an
edge in $E^{-}$ favors assigning its endpoints to different clusters
\cite{bansal2004correlation}. Let $x_i\in\mathbb{Z}_k$ denote the
cluster label assigned to vertex $i$. For nonnegative disagreement
weights $w_{ij}^{+}$ and $w_{ij}^{-}$, the bounded-label
correlation-clustering objective is
\begin{equation}
\begin{aligned}
H_{\mathrm{corr}}(\boldsymbol{x})
&=
\sum_{(i,j)\in E^{+}}
w_{ij}^{+}
\left[
1-f_{ij}^{(\mathrm{same})}(x_i,x_j)
\right]
\\
&\quad+
\sum_{(i,j)\in E^{-}}
w_{ij}^{-}
f_{ij}^{(\mathrm{same})}(x_i,x_j).
\end{aligned}
\label{eq:correlation_clustering_predicate}
\end{equation}
Equivalently, after removing the constant
$\sum_{(i,j)\in E^{+}}w_{ij}^{+}$, the same predicate is assigned the
coefficient
\begin{equation}
A_{ij}^{(\mathrm{same})}
=
\begin{cases}
-w_{ij}^{+}, & (i,j)\in E^{+},\\
\phantom{-}w_{ij}^{-}, & (i,j)\in E^{-}.
\end{cases}
\end{equation}
Thus, the sign of the coefficient determines whether equal values are
favored or penalized. The original correlation-clustering formulation
allows the number of clusters to be selected by the solution; the
finite-domain representation above imposes an upper bound of $k$
clusters.

\paragraph{Representation size.}
If all variables have $k$ states, explicitly materializing a pairwise
interaction table for every edge requires
\begin{equation}
C_{\mathrm{exp}}
=
\Theta(|E|k^2)
\end{equation}
entries. The predicate-based representation stores one coefficient
per signed edge and a constant-size reusable equality predicate,
giving
\begin{equation}
C_{\mathcal{P}}
=
\Theta(|E|).
\end{equation}
The predicate-based representation therefore avoids the $k^2$
pairwise interaction-table expansion for each edge. This count excludes unary terms,
which require an additional $\sum_{i\in V}k_i$ entries when explicitly
stored.

Other problems involving equality or inequality interactions
include frequency assignment \cite{aardal2007frequency}, register
allocation \cite{chaitin1982register}, and uniform metric labeling
\cite{kleinberg2002metric}.
\subsubsection{Comparison across problem classes.}
Table~\ref{tab:formulation_sizes} summarizes the transformation type and representation sizes for the formulations presented above.
The comparison uses explicitly materialized pairwise interaction tables and predicate descriptions for the same state encoding. 
For formulations with auxiliary variables, both representation sizes are evaluated using the same augmented variable domains.

\begin{table*}[!t]
\centering
\small
\caption{Representation-size comparison across problem classes.
``Before'' counts explicitly materialized pairwise interaction-table
entries for the stated encoding; ``After'' counts the predicate
rules, coefficients, supports, and required shared problem data.
Bounds are not comparisons with alternative encodings or complete
QUBO implementations. Auxiliary-variable constructions may require large
domains, and representation savings do not imply faster search.}
\label{tab:formulation_sizes}
\begin{tabular}{@{}p{2.8cm}p{4.1cm}p{4.8cm}p{4.0cm}@{}}
\hline
Problem & Transformation type
& Before: $C_{\mathrm{exp}}$ & After: $C_{\mathcal P}$ \\
\hline
TSP
& Direct adjacency and same-position predicates
& $\Theta(n^4)=\Theta(N^2)$
& $\Theta(n^2)=\Theta(N)$ \\

FJSSP
& Direct precedence and conflict predicates; auxiliary makespan
  variable
& $O(n_{\mathrm{op}}^2T^2n_{\mathrm{mach}}^2
  +n_{\mathrm{op}}Tn_{\mathrm{mach}}C_{\mathrm{ub}})$
& $O(n_{\mathrm{op}}^2+n_{\mathrm{op}}n_{\mathrm{mach}})$ \\

CVRP
& Cumulative-load values with customer-pair-indexed
  travel predicates
& $\Theta(n_{\mathrm{slot}}^2n_{\mathrm{cust}}^2(Q+1)^2)$
  (uniform capacity)
& $O(n_{\mathrm{adj}}n_{\mathrm{cust}}^2
  +n_{\mathrm{slot}}^2+n_{\mathrm{cust}}^2
  +n_{\mathrm{cust}}+n_{\mathrm{veh}})$ \\

0--1 knapsack
& Cumulative-weight values arranged in a chain
& $\Theta(nC^2)$
& $\Theta(n)$ \\

Uncapacitated facility location
& Direct client assignment and facility opening
& $\Theta(n_{\mathrm{cli}}n_{\mathrm{fac}}^2)$
& $\Theta(n_{\mathrm{cli}}n_{\mathrm{fac}})$ \\

Capacitated facility location
& Facility-specific auxiliary variables for cumulative demand
& $O(n_{\mathrm{cli}}n_{\mathrm{fac}}Q_{\max}
  (n_{\mathrm{fac}}+Q_{\max}))$
& $\Theta(n_{\mathrm{cli}}n_{\mathrm{fac}})$ \\

Minimum-weight perfect matching
& Direct partner selection with mutual-consistency predicate
& $\sum_{(i,j)\in E^{(\mathrm{cons})}}k_i k_j$;
  $\Theta(n^4)$ for dense graphs
& $O(|V|+|E|)$;
  $\Theta(n^2)$ for dense graphs \\

Subgraph isomorphism
& Direct injective mapping and edge-preservation predicates
& $\Theta(n_P^2n_T^2)$
& $O(n_P^2+n_T^2)$ \\

Maximum-weight clique
& Selection positions with an unused value $\bot$
& $\Theta(n^4)=\Theta(N^2)$
& $\Theta(n^2)=\Theta(N)$ \\

Minimum linear arrangement
& Direct positions with distance-threshold predicates
& $\Theta(n^4)$ for dense graphs
& $O(n|E|+n^2)$;
  $O(n^3)$ for dense graphs \\

3-SAT
& Clause-variable domain lifting to eight possible values
& $\Theta(m)$ for the lifted encoding
& $\Theta(m)$ (no asymptotic reduction) \\

Graph coloring
& Direct equality predicate
& $\Theta(|E|k^2)$
& $\Theta(|E|)$ \\

Weighted Max-$k$-Cut
& Direct equality predicate with edge weights
& $\Theta(|E|k^2)$
& $\Theta(|E|)$ \\

Bounded-label correlation clustering
& Direct equality predicate with signed coefficients
& $\Theta(|E|k^2)$
& $\Theta(|E|)$ \\
\hline
\end{tabular}
\end{table*}

\subsection{Local Objective Evaluation}
\label{sec:supp_local_eval}
This section derives exact objective differences for changes to the current assignment. We first give an optional interpretation of active predicate terms as an assignment-dependent interaction graph, and then derive single-variable and two-variable swap updates. The graph interpretation is not an additional formulation or a required data structure: the evaluation procedures operate directly on the affected predicate terms. Problem-specific applications, including TSP insertion updates, are presented in Section~\ref{sec:supp_problem_formulations}.

\subsubsection{Dynamic directed graph interpretation}
Recall that $E^{(p)}$ denotes the set of ordered variable pairs associated with predicate type $p$, as defined in Eq.~\eqref{eq:predicate_support}.
For an assignment $\boldsymbol{x}$, we define the active predicate-term set as:
\begin{equation}
\mathcal{A}(\boldsymbol{x}) = \{(i,j,p) : p\in\mathcal{P},\ (i,j)\in E^{(p)},\ f_{ij}^{(p)}(x_i, x_j) = 1\}.
\end{equation}
This set can be interpreted as a \textit{dynamic directed graph} whose vertices represent discrete variables and whose oriented, predicate-labeled edges represent active pairwise terms, each carrying the associated coefficient $A_{ij}^{(p)}$. Multiple predicate types may be supported and active for the same ordered variable pair. The interpretation therefore retains the predicate label $p$ rather than merging all contributions into one unlabeled edge. The graph changes with the assignment, whereas the support sets and coefficients belong to the fixed formulation. It provides a view of the active objective contributions, including ordinary costs and constraint penalties. It is not a separate proposal and need not be explicitly constructed or stored. Unary terms remain outside this pairwise interpretation.

For a proposed change from $x$ to $x'$, the objective difference depends on the predicate terms whose values change, and both newly active and newly inactive terms must be included. Evaluating only the terms active under the original assignment would omit terms activated by the change. The procedures below therefore evaluate the affected supported predicates before and after the update, without materializing the active graph.

\paragraph{Use in local evaluation.} 
The dynamic interaction graph records the predicate terms that are active under the current assignment. However, candidate evaluation cannot inspect only the currently active terms, because an inactive predicate may become active after a variable update.

For a candidate update $x_i\leftarrow a$, the implementation therefore traverses all supported predicate terms incident to variable $x_i$. For each such term, it evaluates the predicate before and after the candidate update and accumulates
\begin{equation} 
  A_{ij}^{(p)} \left[ f_{ij}^{(p)}(a,x_j) - f_{ij}^{(p)}(x_i,x_j) \right] 
\end{equation}
when $i$ is the first argument, with the analogous expression used when $i$ is the second argument. If the move is accepted, the active status of each affected predicate term is updated accordingly.

Thus, the static supports $E^{(p)}$ determine the terms that must be examined, whereas the dynamic interaction graph records which of those terms currently contribute to the objective.

\subsubsection{Single-variable update}
\label{sec:supp_single_update}
Recall that the objective in Eq.~\eqref{eq:predicate_objective} is expressed as a sum of unary contributions and pairwise predicate terms. Each predicate type $p$ is associated with an ordered-pair support $E^{(p)}$, as defined in Eq.~\eqref{eq:predicate_support}.
Each support $E^{(p)}$ consists of ordered variable pairs, so the argument order of every predicate term is fixed by the formulation. A symmetric interaction may use a canonical order such as $i<j$ and need not be stored in both orientations.
Define the outgoing and incoming incident-term sets as
\begin{align}
\mathcal{N}_i^{\mathrm{out}} &:= \{(j,p):p\in\mathcal{P},\ (i,j)\in E^{(p)}\},\\
\mathcal{N}_i^{\mathrm{in}} &:= \{(j,p):p\in\mathcal{P},\ (j,i)\in E^{(p)}\}.
\end{align}
Therefore, when the variable $x_i$ is assigned a candidate value $a \in \mathbb{Z}_{k_i}$, the local contribution is
\begin{equation}
\begin{aligned}
H_i(a;\boldsymbol{x}_{-i}) &= Q_i(a)\\
&\quad+\sum_{(j,p)\in\mathcal{N}_i^{\mathrm{out}}} A_{ij}^{(p)}f_{ij}^{(p)}(a,x_j)\\
&\quad+\sum_{(j,p)\in\mathcal{N}_i^{\mathrm{in}}} A_{ji}^{(p)}f_{ji}^{(p)}(x_j,a).
\end{aligned}
\end{equation}
The fixed orientation places each incident supported term in exactly one of these sums. Distinct predicate types on the same pair contribute separately, without counting any individual supported term twice.
This expression contains exactly the terms affected by changing $x_i$ while leaving all other variables fixed. Hence the local energy difference for the move $x_i \to a$ is
\begin{equation}
\Delta E(x_i \to a) 
= H_i(a;\boldsymbol{x}_{-i}) - H_i(x_i;\boldsymbol{x}_{-i}).
\end{equation}
This identity is the basis of the local update logic used in the GPU implementation: only the neighborhood of node $i$ is evaluated, rather than the full objective function.

Algorithm~\ref{alg:predicate_delta} gives the complete pseudocode of the \textsc{PredicateDelta} operation using these incident-term sets. The abstract separation makes the argument order explicit; an implementation may instead use a unified incident-term list with orientation information and need not allocate two separate lists.

\begin{algorithm}[t]
\caption{Exact objective difference for a single-variable update (\textsc{PredicateDelta}).}
\label{alg:predicate_delta}
\begin{algorithmic}[1]
\Function{PredicateDelta}{$F', \boldsymbol{x}, i, a$}
    \State $\Delta E \leftarrow Q_i(a) - Q_i(x_i)$
  \For{$(j,p)\in\mathcal{N}_i^{\mathrm{out}}$}
    \State $\Delta E \leftarrow \Delta E
      + A_{ij}^{(p)}\left[f_{ij}^{(p)}(a,x_j)-f_{ij}^{(p)}(x_i,x_j)\right]$
  \EndFor
  \For{$(j,p)\in\mathcal{N}_i^{\mathrm{in}}$}
    \State $\Delta E \leftarrow \Delta E
      + A_{ji}^{(p)}\left[f_{ji}^{(p)}(x_j,a)-f_{ji}^{(p)}(x_j,x_i)\right]$
    \EndFor
    \State \Return $\Delta E$
\EndFunction
\end{algorithmic}
\end{algorithm}

\subsubsection{Two-variable Swap update}
\label{sec:supp_swap_update}
For a Swap move between two variables $x_i$ and $x_\ell$, the total energy change can be evaluated by decomposing the update into two sequential one-variable transitions. First, we move $x_i$ to the state of $x_\ell$, and second, we move $x_\ell$ to the original state of $x_i$ under the updated local environment. The first step is
\begin{equation}
\Delta E(x_i \to x_\ell) 
= H_i(x_\ell;\boldsymbol{x}_{-i}) - H_i(x_i;\boldsymbol{x}_{-i})
\end{equation}
The second step is evaluated with the first update already applied, so that
\begin{equation}
\Delta E(x_\ell \to x_i \mid x_i = x_\ell) 
= H_\ell(x_i;\boldsymbol{x}_{- \ell}) - H_\ell(x_\ell;\boldsymbol{x}_{- \ell})
\end{equation}
Combining the two sequential updates yields the total Swap energy difference:
\begin{equation}
\Delta E(x_i \leftrightarrow x_\ell) 
= H_i(x_\ell;\boldsymbol{x}_{-i}) - H_i(x_i;\boldsymbol{x}_{-i}) + H_\ell(x_i;\boldsymbol{x}_{- \ell}) - H_\ell(x_\ell;\boldsymbol{x}_{- \ell})
\end{equation}
This decomposition preserves the exact objective change while permitting the implementation to reuse the same local predicate-gated evaluation logic for both single-variable and multi-variable neighborhood moves.

\subsection{Experimental instances and settings} 
\label{sec:supp_instance_generation}
The performance evaluation uses two types of TSP instances: benchmark instances from TSPLIB \cite{reinelt1991tsplib} and synthetically generated random Euclidean instances. 
The TSPLIB instances used in Sections~\ref{sec:distributed_experiments} are listed in the corresponding experimental settings below.

\paragraph{Random TSP instances.}
For a random TSP instance with $n$ cities, the coordinates of each city $i$ are sampled independently from a continuous uniform distribution on the unit square:
\begin{equation} 
    x_i \sim \mathcal{U}(0,1), \qquad y_i \sim \mathcal{U}(0,1), \qquad i=1,\ldots,n. 
\end{equation} 
The coordinates are sampled independently across both cities and coordinate dimensions. The distance between cities $i$ and $j$ is defined as the Euclidean distance
\begin{equation} 
    d_{ij} = \sqrt{(x_i-x_j)^2+(y_i-y_j)^2}. 
\end{equation} 
The resulting distance matrix is symmetric, with $d_{ij}=d_{ji}$ and $d_{ii}=0$. For each generated instance, the same distance matrix is used by all solvers included in the comparison. Instance-generation randomness determines the city coordinates and distance matrix, whereas solver-specific search seeds affect only the stochastic search performed on a fixed instance.
For the time-to-target experiments, 10 independently generated instances are used at each evaluated problem size from $n=100$ to $n=1{,}000$, and each instance is evaluated using 10 search seeds. For the distributed experiments, 10 independently generated instances are used for each of $n=4{,}000$ and $n=8{,}000$, denoted TSP4000 and TSP8000, respectively.

\subsection{Experimental instances and settings}
\label{sec:supp_instances}
The proposed solver was evaluated using four NVIDIA H100 GPUs on one ABCI-Q compute node in the solver-comparison experiments. The distributed-search experiments used 1 to 256 nodes, corresponding to 4 to 1,024 H100 GPUs, with 80~GB of HBM per GPU. Each GPU maintained an independent replica set. The search budgets and stopping criteria are specified below. Reported runtimes for the proposed solver use the wall-clock interval recorded as \texttt{runtime\_sec}. This interval includes GPU memory allocation, host-to-device model transfers, replica initialization and warm-up, local search, inter-GPU communication and synchronization, and final result retrieval within the solver call. It excludes instance generation, model-file loading, host-side table preprocessing performed before the solver call, MPI/NVSHMEM initialization, and final result-file writing. This timing definition concerns solver runtimes, not the isolated local-evaluation timings in Figure~\ref{fig:runtime_profile}(b). 

\paragraph{Solver and hardware configurations for time-to-target comparison}
The time-to-target comparison in Figure~\ref{fig:solver_comparison} uses
the solver and hardware configurations specified below. The CPU baselines were executed on separate systems from the proposed solver.
Consequently, the reported wall-clock times compare the complete
evaluated solver--hardware configurations and are not normalized for
hardware equivalence.

For the proposed solver, each GPU maintained an independent replica set and a complete
local copy of the predicate-based TSP formulation. The
instance-specific targets were defined using the solution quality
reached with a search budget of 60,000 iterations.

Gurobi Optimizer version 12.0.3 was executed on a system with two AMD
EPYC 7713 64-core processors and 1~TiB of RAM. The solver was limited
to 32 threads. The parameter settings included
\texttt{MIPFocus=1} and \texttt{Heuristics=0.5}.

OR-Tools CP-SAT version 9.15.6755 was executed on a system with two
Intel Xeon E5-2650 v4 12-core processors and 62~GiB of RAM. CP-SAT
used 24 workers, corresponding to all available physical cores. No
explicit memory limit was imposed. Runs above 600 cities terminated
because the available host memory was insufficient; these runs are
distinguished from runs that completed normally but did not reach the
target within the runtime limit.

LKH version 3.0.14 was executed on a system with two Intel Xeon
E5-2650 v4 12-core processors and 62~GiB of RAM. LKH used one CPU
thread. The parameter \texttt{RUNS} was set to 1, so each invocation
performed one independent LKH run. Repeated solver seeds correspond
to separate invocations rather than multiple internal runs within one
invocation.

A common runtime limit of 3,600 seconds was applied to all solvers and
problem sizes. For each solver run, time-to-target was defined as the
first wall-clock time at which the solver reached the
instance-specific target. Runs that completed normally but did not
reach the target within 3,600 seconds were recorded as not reached.
OR-Tools CP-SAT runs that terminated because of insufficient memory
were recorded separately from time-limit failures.

For each instance, only runs that reached the target contributed to the
seed-averaged time-to-target. Unreached runs were not assigned the
runtime limit, and instances with no reached seeds were excluded from
the across-instance mean and standard deviation. Thus, the plotted
statistics are conditional on target attainment, with potentially
different numbers of contributing seeds and instances across solver
configurations. They do not account for the cost of unsuccessful
attempts and cannot alone characterize unconditional search performance.

\paragraph{Multi-GPU solver.}
The Multi-GPU experiments in Figure~\ref{fig:abciq_scaling} use TSP4000 and TSP8000, with 10 independently generated instances of each size, together with the TSPLIB instances d15112 and bna56769 \cite{reinelt1991tsplib}. Each GPU performs 60,000 search iterations. The experiments use 1 to 256 compute nodes with four H100 GPUs per node, so increasing the node count increases the total search effort rather than reducing a fixed total workload. 

\subsection{Extended Related Work}
 This section provides additional context for the optimization algorithms, distributed-search architecture, benchmark problems, and implementation technologies used in this study. The methods reviewed below are not presented as new contributions; rather, they clarify which components are established and how they are combined with the proposed formulation.

\paragraph{Quantum-annealing-inspired optimization algorithms}
Several classical algorithms have been developed by emulating or abstracting physical processes associated with quantum annealing and Ising machines, theoretically grounded in the mapping between stoquastic quantum systems and classical stochastic processes. This field has progressed from specialized hardware architectures---such as custom CMOS and digital annealers---to general-purpose, massively parallel classical accelerators. Notably, Simulated Bifurcation \cite{goto2019simulatedbifurcation,goto2021high} and Momentum Annealing \cite{okuyama2019binary} established that continuous-variable Hamiltonian updates could exploit GPU thread parallelism for simultaneous variable updates, with scale-out architectures extending these dynamics across multi-chip systems \cite{tatsumura2021scaling}. Following this advancement on general-purpose hardware, high-throughput annealing platforms based on massively parallel stochastic sampling were developed, including the Fixstars Amplify Annealing Engine \cite{fixstars_amplify_ae} and vector-supercomputer-accelerated systems such as the NEC Vector Annealer \cite{nec_vector_annealer}. Comparative studies have benchmarked variants of simulated coherent Ising machines and simulated bifurcation across diverse graph topologies \cite{zeng2024performance}. These methods primarily concern search dynamics for a given Ising or quadratic model. The Predicate-Based Formulation is complementary: it addresses the representation of structured multi-valued interactions before explicit expansion and can, in principle, be combined with different compatible search dynamics.

\paragraph{Simulated annealing and parallel tempering}
The local search procedure used in this study builds on established stochastic optimization methods. Simulated annealing accepts energy-increasing transitions with a temperature-dependent probability to reduce trapping in local minima \cite{kirkpatrick1983optimization}. Replica Monte Carlo and exchange Monte Carlo introduced the exchange of configurations between replicas at different temperatures \cite{swendsen1986replica,hukushima1996exchange}; this family of methods is commonly described as parallel tempering or replica exchange \cite{earl2005parallel}. In the present solver, these established mechanisms provide the search dynamics, whereas the Predicate-Based Formulation supplies the exact objective and local objective differences without materializing the expanded interaction table. Algorithm~\ref{alg:single_gpu} uses parallel tempering as the outer search mechanism: each replica maintains an assignment, objective value, and temperature, while candidate objective differences are computed by the predicate-gated local evaluation defined in the main text.

\paragraph{Distributed island-model optimization}
Island-model optimization distributes local searches across multiple GPUs and periodically migrates selected states or individuals between them. The generalized island model extends this principle beyond genetic algorithms to a broad class of global optimization methods, including simulated annealing \cite{izzo2012generalized}. Migration topology and communication structure can affect exploration and convergence \cite{rucinski2012migration}. Algorithm~\ref{alg:multi-gpu} follows this established principle: GPUs execute Algorithm~\ref{alg:single_gpu} independently, select a bounded set of donor assignments, exchange those assignments, and inject received states into local replica sets. The distributed-search concept is therefore not introduced as a new island model. The relevant integration in this study is that the compact Predicate-Based Formulation can be replicated in full on each GPU, so migration transfers selected assignments rather than model coefficients.

\paragraph{Problem-specific routing solvers and benchmarks}
The Lin--Kernighan heuristic introduced variable-depth edge exchanges for the traveling salesperson problem \cite{lin1973effective}, and LKH provides a highly effective implementation with candidate-set mechanisms and refined search control \cite{helsgaun2000effective}. Concorde represents a complementary exact-solver framework for symmetric TSP instances \cite{applegate2006tsp,concordeSolver}. TSPLIB provides standardized benchmark instances and reference information for TSP-related problems \cite{reinelt1991tsplib}. These methods and resources serve as problem-specific baselines and benchmarks in the present study. The Predicate-Based Formulation does not replace specialized TSP knowledge; instead, it retains structural relations such as cyclic adjacency so that compatible neighborhood operations can be used within a common discrete quadratic representation.

\paragraph{FJSSP and CVRP literature}
The flexible job-shop scheduling problem extends job-shop scheduling by allowing operations to be assigned to alternative machines. Brandimarte formulated and studied flexible job-shop routing and scheduling using tabu search and introduced benchmark instances that remain widely used \cite{brandimarte1993routing}. In this study, FJSSP is used to demonstrate how precedence, machine eligibility, and machine-conflict relations can be expressed as predicates; no large-scale FJSSP performance claim is made from the TSP experiments. The capacitated vehicle routing problem originates from the classical truck-dispatching formulation \cite{dantzig1959truck}, and modern benchmark sets provide diverse CVRP instances spanning different customer distributions and structural characteristics \cite{uchoa2017new}. The Supplementary formulation illustrates how capacity and route-continuity conditions may be incorporated through additional states, predicates, or projection mechanisms; it demonstrates representational applicability but is not part of the large-scale performance evaluation reported in the main text.

\paragraph{Structured energy models and additional conceptual context}
Beyond factor graphs, structured energy models assign scalar energies to structured outputs and perform prediction through energy minimization \cite{belanger2016spen}. Such work provides broader context for representing structured dependencies in an objective function. The present study differs in scope: it focuses on exact discrete quadratic objectives, explicit storage-complexity conditions, and predicate-gated local objective differences. This literature is therefore conceptually related but is not used as the direct computational framework of the proposed solver.


\subsection{Notation and Symbol Correspondence} \label{sec:supp_notation} 
This section summarizes the notation used in the general formulation, the optimization procedure, and the problem-specific formulations. Symbols are assigned a single primary meaning whenever possible. Problem-specific quantities use descriptive subscripts where needed to distinguish unrelated concepts. 
\begin{table}[!t] 
    \centering 
    \caption{Notation for the general Predicate-Based Formulation.} \label{tab:notation_general} 
    \begin{tabular}{@{}ll@{}} \hline 
        Symbol & Definition \\ \hline 
        $n$ & Number of discrete variables \\ 
        $x_i$ & Discrete variable indexed by $i$ \\
        $\mathbb{Z}_{k_i}$ & Domain of variable $x_i$: $\{0,\ldots,k_i-1\}$ \\
        $k_i$ & Number of possible values in the domain of variable $x_i$ \\
        $\boldsymbol{x}$ & Assignment of all variables \\ 
        $\boldsymbol{x}_{-i}$ & Assignment of all variables except variable $x_i$ \\
        $N=\sum_{i=1}^{n}k_i$ & Total number of possible values across all variables \\
        $F$ & Original problem instance \\ 
        $F'$ & Problem instance augmented with the predicate representation \\ 
        $H(\boldsymbol{x})$ & Objective value of assignment $\boldsymbol{x}$ \\ 
        $Q_i(a)$ & Unary contribution for value $a$ of variable $x_i$ \\
        $Q_{ij}(a,b)$ & Pairwise contribution for values $(a,b)$ of variables $(x_i,x_j)$ \\
        $E$ & Set of interacting variable pairs \\ 
        $p$ & Predicate-type index \\ 
        $\mathcal{P}$ & Set of predicate types \\
        $E^{(p)}$ & Support of predicate type $p$ as ordered variable pairs \\
        $f_{ij}^{(p)}(a,b)$ & Predicate of type $p$ for ordered pair $(x_i,x_j)$ \\ 
        $A_{ij}^{(p)}$ & Coefficient associated with $f_{ij}^{(p)}$ \\ 
        $H_i(a;\boldsymbol{x}_{-i})$ & Local objective contribution involving variable $x_i$ \\
        $\Delta_i(a;\boldsymbol{x})$ & Objective difference for changing $x_i$ to $a$ \\ 
        $U$ & Description size of unary terms \\ 
        $C_{\mathrm{exp}}$ & Number of entries in expanded pairwise interaction tables \\ 
        $C_{\mathcal{P}}$ & Description size of the predicate decomposition \\ 
        \hline 
    \end{tabular} 
\end{table}

\begin{table}[!t] \centering \caption{Notation for the replica-based optimization procedure.} \label{tab:notation_algorithm} 
    \begin{tabular}{@{}ll@{}} \hline 
        Symbol & Definition \\ \hline 
        $n_{\mathrm{rep}}$ & Number of replicas in a replica set \\ 
        $r$ & Replica index \\ 
        $\boldsymbol{x}_r$ & Assignment stored by replica $r$ \\ 
        $h_r=H(\boldsymbol{x}_r)$ & Objective value of replica $r$ \\ 
        $\tau_r$ & Temperature assigned to replica $r$ \\ 
        $\mu_r$ & Candidate move proposed for replica $r$ \\ 
        $\Delta_r$ & Exact objective difference of the candidate move for replica $r$ \\ 
        $\Pr\nolimits_{\mathrm{acc}}$ & Move-acceptance probability \\ 
        $\Pr\nolimits_{\mathrm{ex}}$ & Replica-exchange probability \\ 
        $\mathcal{R}$ & Replica set \\ 
        $\mathcal{R}_w$ & Local replica set maintained by GPU $w$ \\ 
        $\mathcal{S}_w$ & Donor set selected by GPU $w$ \\ 
        $K$ & Maximum number of donors selected by each GPU \\ \hline 
    \end{tabular} 
\end{table}

\begin{table*}[!t]
\centering
\caption{Problem-specific notation used in the representative
formulations. Auxiliary variables are listed separately from the
original decision variables.}
\label{tab:notation_problem_specific}
\begin{tabular}{@{}p{2.8cm}p{3.1cm}p{3.3cm}p{3.5cm}p{3.2cm}@{}}
\hline
Problem
& Primary decision variables
& Auxiliary variables or value components
& Main problem parameters
& Relation supports \\
\hline

TSP
& $x_i$: tour position of city $i$
& None
& Number of cities $n$; travel cost $d_{ij}$
& City pairs $i<j$ \\

FJSSP
& $x_u=(t_u,m_u)$,
  $u\in\mathcal{O}$
& Makespan variable $C$
& Eligible machines $\mathcal{M}_u$;
  processing time $p_u(m)$;
  bounds $T$ and $C_{\mathrm{ub}}$
& $E_{\mathrm{prec}}$,
  $E_{\mathrm{conf}}$ \\

CVRP
& $x_s=(c_s,b_s)$,
  $s\in\mathcal{S}$
& Cumulative load $b_s$ is included in $x_s$
& Demand $q_c$; capacity $Q_v$;
  travel cost $d_{ab}$; route bound $L$
& Consecutive positions $\mathcal{B}$;
  unordered position pairs \\

0--1 knapsack
& $x_i=(y_i,z_i)$
& Cumulative weight $z_i$ is included in $x_i$
& Item value $v_i$; weight $w_i$;
  capacity $C$
& Consecutive item pairs $(i-1,i)$ \\

Uncapacitated facility location
& Client-assignment variable $x_i$;
  facility-opening variable $y_j$
& None
& Opening cost $F_j$;
  assignment cost $c_{ij}$
& Client--facility pairs
  $(i,j)\in\mathcal{C}\times\mathcal{F}$ \\

Capacitated facility location
& Client assignment $x_i$;
  facility-opening variable $y_j$
& $s_{ji}=(a_{ji},z_{ji})$
& Demand $d_i$; capacity $C_j$;
  opening cost $F_j$;
  assignment cost $c_{ij}$
& Client--facility consistency pairs and
  facility-specific load chains \\

3-SAT
& Boolean variables $x_i\in\{0,1\}$
& Clause variable $s_c\in\mathbb{Z}_8$
& Variable indices $i_{c\ell}$;
  negation indicator $\sigma_{c\ell}$
& Clause--variable incidence pairs
  $(c,i_{c\ell})$ \\

Graph coloring
& $x_i\in\mathbb{Z}_k$: color of vertex $i$
& None
& Number of colors $k$;
  penalty $\lambda_{ij}$
& Graph edges $(i,j)\in E$ \\

Weighted Max-$k$-Cut
& $x_i\in\mathbb{Z}_k$: partition of vertex $i$
& None
& Number of partitions $k$;
  edge weight $w_{ij}$
& Graph edges $(i,j)\in E$ \\

Bounded-label correlation clustering
& $x_i\in\mathbb{Z}_k$: cluster label of vertex $i$
& None
& Disagreement weights $w_{ij}^{+}$ and $w_{ij}^{-}$
& Signed edges $E^{+}\cup E^{-}$ \\
\hline
\end{tabular}
\end{table*}

\end{document}